\documentclass{article}

    \PassOptionsToPackage{numbers, compress}{natbib}
    \PassOptionsToPackage{dvipsnames}{xcolor}

 \usepackage[main, final]{neurips_2026}

\usepackage[verbatim]{minted}   
\usepackage[utf8]{inputenc} 
\usepackage[T1]{fontenc}    
\usepackage{url}            
\usepackage{booktabs}       
\usepackage{amsfonts}       
\usepackage{nicefrac}       
\usepackage{microtype}      
\usepackage{xcolor}         

\usepackage{amsmath}
\usepackage{amsthm}
\newtheorem{lemma}{Lemma}

\newtheorem{theorem}{Theorem}
\usepackage{graphicx}
\usepackage{soul}
\usepackage{amssymb} 
\usepackage{hhline}
\usepackage{multirow}
\usepackage[table,xcdraw]{xcolor}
\usepackage{threeparttable}
\usepackage{array}
\usepackage{adjustbox}
\usepackage{caption}
\usepackage{tikz}
\newcommand*\circled[1]{\tikz[baseline=(char.base)]{
            \node[shape=circle,draw,inner sep=0.5pt] (char) {#1};}}

\usepackage{colortbl}
\usepackage{amsfonts}
\newcolumntype{L}[1]{$>${\raggedright\let\newline\\\arraybackslash\hspace{0pt}}m{#1}}
\newcolumntype{C}[1]{$>${\centering\let\newline\\\arraybackslash\hspace{0pt}}m{#1}}
\newcolumntype{R}[1]{$>${\raggedleft\let\newline\\\arraybackslash\hspace{0pt}}m{#1}}

\usepackage{algorithm}
\usepackage{algpseudocode}
\usepackage{tabularx} 
\usepackage{subcaption}
\usepackage{wrapfig} 
\usepackage{booktabs} 
\usepackage[most]{tcolorbox}
\definecolor{lightgray}{gray}{0.95} 

\usepackage[most]{tcolorbox}
\usepackage{xcolor}
\definecolor{lightblue}{RGB}{220,235,250}
\definecolor{lightred}{RGB}{250,225,225}
\newcommand{\hlblue}[1]{\begingroup\setlength\fboxsep{1pt}\colorbox{lightblue}{$#1$}\endgroup}
\newcommand{\hlred}[1]{\begingroup\setlength\fboxsep{1pt}\colorbox{lightred}{$#1$}\endgroup}

\usepackage{titletoc}
\usepackage{hyperref}
\usepackage[capitalise,nameinlink]{cleveref}
\newtcolorbox{findingbox}{
  enhanced,
  colback=white,                 
  colframe=green!60!black,       
  boxrule=0.9pt,                 
  arc=3mm,                       
  left=5pt,right=5pt,          
  top=5pt,bottom=5pt,            
  boxsep=0pt,
}

\theoremstyle{definition} 

\title{CURE: Coupled User-Grouped Reinforcement Learning for Cross-Domain Recommendation with Non-Overlapping Users}

\author{%
\begin{tabular}{ccccc}
Hyeongjun Yun\textsuperscript{1,2} &
Taesan Kim\textsuperscript{1} &
Dongjoon Hong\textsuperscript{1} &
Junui Hong\textsuperscript{1} &
Jihoon Oh\textsuperscript{1}
\\[0.4em]
Kijung Park\textsuperscript{1} &
MinCheol Cho\textsuperscript{1} &
Kihyuk Song\textsuperscript{1} &
Jaegul Choo\textsuperscript{2} &
Chung Park\textsuperscript{1}\thanks{Corresponding Author: \texttt{cpark88kr@gmail.com}, \texttt{skt.cpark@sk.com}}
\\[0.7em]
\multicolumn{5}{c}{
  \textsuperscript{1}SK Telecom
  \qquad
  \textsuperscript{2}KAIST
}
\end{tabular}
}

\begin{document}

\maketitle

\begin{abstract}
Cross-Domain Recommendation is essential for enabling cross-sell in multi-service platforms; however, limited user overlap and strict cross-service data-sharing constraints often result in little to no ground-truth supervision for cross-domain learning.
To bridge this gap, we propose an LLM-based framework for cross-domain recommendation in the non-overlapping user scenario.
First, we propose an agentic pipeline that constructs cross-domain pseudo supervision, which is unavailable in the non-overlapping user scenario, by leveraging a user’s source-domain history to generate a target-domain item recommendation. 
Using this dataset, we further propose \underline{C}oupled \underline{U}ser-G\underline{R}ouped R\underline{E}inforcement Learning (CURE), which induces coupling between in- and cross-domain gradient updates via user-level joint normalization, thereby calibrating synthetic cross-domain updates against reliable in-domain signals.
We provide a theoretical analysis showing that user-level coupling stabilizes policy updates under imperfect pseudo supervision and improves cross-domain generalization.
Experiments on Amazon Reviews and MovieLens show consistent gains over baselines in cross-domain recommendation, while also improving in-domain performance.
An online A/B test demonstrates a statistically significant 56\% lift in click-through rate over existing ML methods\footnote[1]{We released our data and code to support reproducibility (\color[HTML]{0037D7}\url{https://github.com/cpark88/CURE}).}.
\end{abstract}
\section{Introduction}
Cross-Domain Recommendation (CDR) refers to recommender systems that integrate user behavioral signals from multiple service domains to improve recommendation performance in a target or newly introduced domain~\citep{park2024pacer}.
This paradigm is particularly important in real-world platforms that operate diverse services—such as the commerce, video, and music ecosystems of \textit{Amazon}—where CDR serves as a core technology for cross-sell strategies.

\begin{wrapfigure}[9]{r}{0.47\textwidth}  
\vspace{-2.0em} 
  \centering
  \includegraphics[width=0.47\textwidth]{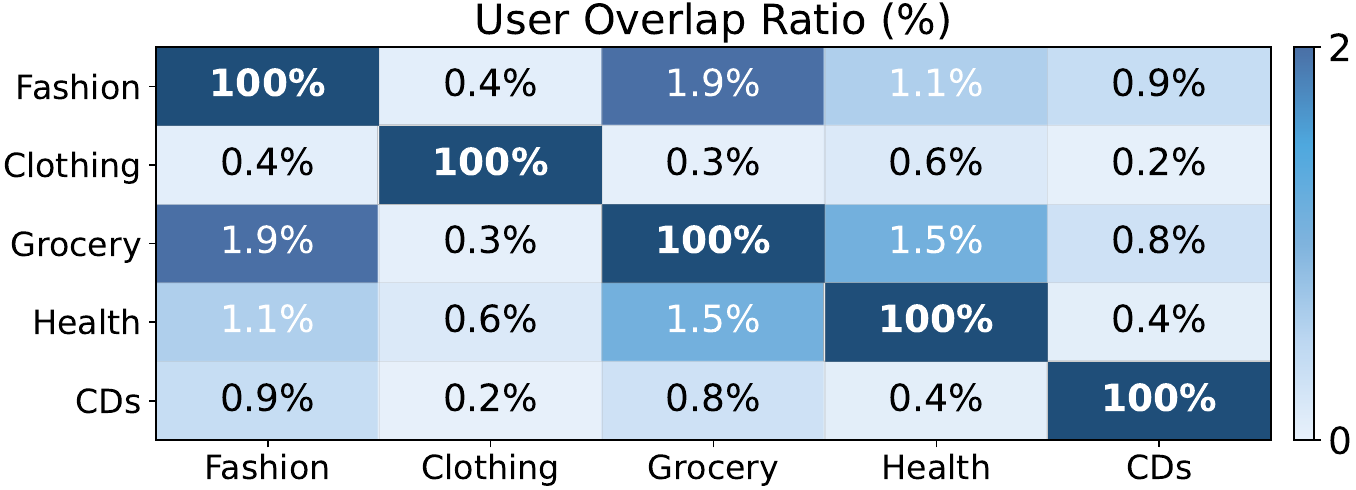}
\caption{
User overlap ratios across Amazon domains. Off-diagonal values are uniformly low, indicating minimal cross-domain overlap.
}
  \label{fig:non_overlapping_intro}
\end{wrapfigure}

Despite its importance, real-world CDR faces a fundamental challenge arising from the imbalance of user behavioral data across service domains. 
Many users exhibit rich interaction histories in a small number of domains, while having little to no purchase or interaction records in others, often due to practical or legal constraints that limit the sharing of user information across service domains~\citep{liu2024mcrpl}.
We refer to this setting as the cross-domain recommendation with \textbf{non-overlapping users} (Fig.~\ref{fig:non_overlapping_intro})~\citep{kim2026mergerec,chen2025leave}.
In such cases, even when abundant user histories are available in a source domain, the absence of overlapping interactions in the target domain prevents the construction of ground-truth supervision for cross-domain recommendation.
However, in contrast to this practical reality, most prior CDR studies are developed under the assumption of overlapping scenarios, where users possess sufficient interaction histories across multiple domains and serve as effective bridges for cross-domain knowledge transfer~\citep{cao2022contrastive}.
Such assumptions rarely hold in real-world industrial systems, thereby limiting the direct applicability of existing CDR methods in practice.

Therefore, our goal is to train an LLM-based recommender that conditions on a user’s source-domain history and flexibly recommends items from candidate sets in different target domains, enabling cross-domain recommendation in the non-overlapping user scenario.
Moreover, our model generates natural-language rationales for its recommendations, leveraging the LLM’s reasoning capability to enhance user engagement.
To this end, we introduce two complementary components: (1) an \underline{A}gentic \underline{S}ynthetic Data Generation \underline{P}ipeline (ASP) and (2) a \underline{C}oupled \underline{U}ser-G\underline{R}ouped R\underline{E}inforcement Learning (CURE).
ASP is a multi-agent pipeline that synthesizes high-quality cross-domain training data, which is otherwise unavailable in the non-overlapping user scenario.
For in-domain cases (history and target item from the same domain), ASP generates rationales for ground-truth recommendations; for cross-domain cases (history and target item from different domains), it retrieves semantically related target-domain candidates, selects an item, and generates its rationale.
The synthetic data exhibit statistically significant consistency with human judgments in post-hoc evaluation.

While ASP provides pseudo supervision for cross-domain recommendation, effectively integrating synthetic cross-domain signals with reliable in-domain interactions requires a principled coupling mechanism that enables cross-domain transfer without corrupting in-domain learning.
Accordingly, we propose CURE, a reinforcement learning framework that explicitly aligns in- and cross-domain reward signals at the user level, built upon an adaptation of Group Relative Policy Optimization (GRPO).
Specifically, for each user, we group in-domain (ground-truth) and cross-domain (synthetic) samples sharing the same context. 
Rewards are then normalized and compared within these user-specific groups, ensuring that all samples from the same user are placed in a single mini-batch prior to policy updates.
Moreover, we design a recommendation-specific reward that encourages correct predictions and adaptively calibrates reward scales across domains, enabling stable within-user normalization.
Intuitively, CURE \textbf{cures} noisy cross-domain supervision by anchoring it to reliable in-domain signals, even in challenging non-overlapping user scenarios.

Moreover, our theoretical analysis shows that CURE’s user-level coupling anchors cross-domain updates to reliable in-domain signals, reducing the sensitivity of normalized policy updates to noisy pseudo supervision and yielding more stable cross-domain learning than uncoupled training (i.e., vanilla GRPO).
We evaluate CURE through large-scale experiments on the Amazon Reviews dataset spanning five service domains and on MovieLens, where it generally outperforms state-of-the-art baselines in both in- and cross-domain recommendation tasks.
Moving beyond a purely academic study, \textbf{our model was deployed in a large-scale production environment to validate its real-world impact}. 
Even in challenging non-overlapping scenarios, an online A/B test yielded a statistically significant 56\% relative lift in click-through rate over the production baseline.
\vspace{-0.3cm}
\section{Preliminaries}
\vspace{-0.35cm}
\noindent\textbf{Definition 1. Cross-Domain.}
Let the domain set be denoted as $\mathcal{D}$.
A specific domain is denoted by $d \in \mathcal{D}$, and the set of items belonging to domain $d$ is expressed as $\mathcal{V}^d$.
Given two distinct domains $d, \tilde{d} \in \mathcal{D}$ with $d \neq \tilde{d}$, we treat $d$ as the \textit{source domain} where user histories are observed and $\tilde{d}$ as the \textit{target domain} from which candidates and recommended items are drawn.
We refer to this source (user history)–target (next item) formulation as the cross-domain recommendation setting.

\noindent\textbf{Definition 2. Non-Overlapping User Sequence}: We represent a user’s interaction sequence in the source domain $d \in \mathcal{D}$ as $I^{d} = (i_{1}^{d}, i_{2}^{d}, \ldots, i_{n}^{d})$, where interactions are ordered chronologically and $n$ is the sequence length.
Each interaction $i^{d}$ is associated with an item’s textual metadata (title and description) and, when available, user-generated feedback such as a review and a rating.
Then, we set the ground-truth next item $i_{n+1}^{d}=i^{d}_{+} \in \mathcal{V}^{d}$ that the user interacted with following the historical interaction sequence $I^{d}$.
\textbf{Note that in the non-overlapping user scenario, we assume that the user history $I^{d}$ contains no items from other domains.}
Based on this formulation, we construct an initial in-domain training dataset $\mathcal{S}^{d} = \{(I^{d}, i^{d}_{+})\}$.
\vspace{-0.3cm}
\vspace{-0.07cm}
\section{Methodology}
\vspace{-0.3cm}
\subsection{Agentic Synthetic Data Generation Pipeline (ASP)}
\vspace{-0.2cm}

\begin{wrapfigure}[11]{r}{0.55\textwidth}  
\vspace{-1.7em} 
  \centering
  \includegraphics[width=0.55\textwidth]{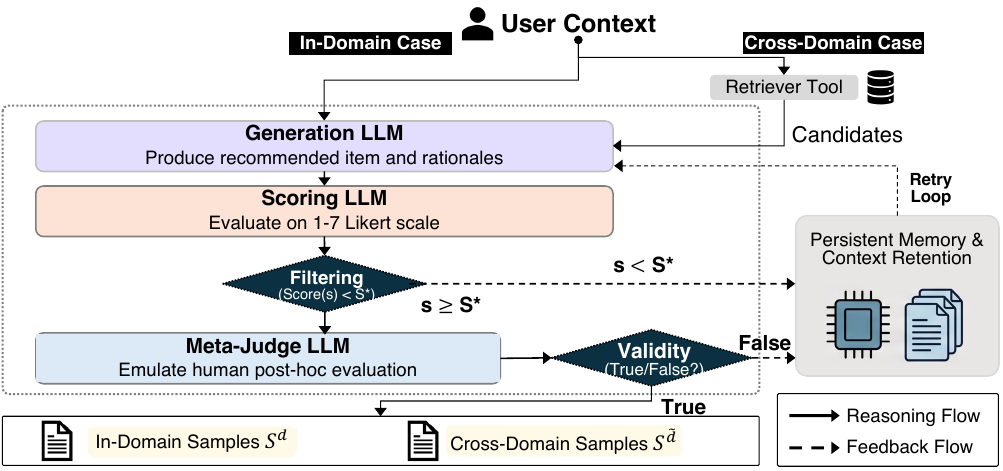}
\caption{
Overview of the ASP pipeline.
$S^*$ denotes the score threshold.
}
  \label{fig:agentic}
\end{wrapfigure}

As shown in Fig.~\ref{fig:agentic}, given the in-domain training set $\mathcal{S}^{d}$, we use ASP to construct additional cross-domain training samples by conditioning on the source-domain user history $I^{d}$.
We define \textbf{in-domain recommendation} as the case where the user history, candidate items, and recommended item share the same domain, whereas \textbf{cross-domain recommendation} refers to the case where the user history domain differs from that of the candidate and recommended items, corresponding to the non-overlapping user scenario.
\circled{1} For the in-domain case, given $(I^{d}, i_{+}^{d})$, we generate the rationale $r_{+}^{d}$ that explains why the ground-truth item $i_{+}^{d}$ is recommended to the user.
\circled{2} For the cross-domain case, where no ground-truth exists, we use the same anchored user history $I^{d}$ to generate the most semantically relevant item $i_{+}^{\tilde{d}}$ and its corresponding rationale $r_{+}^{\tilde{d}}$, where $\tilde{d} \in \mathcal{D} \setminus \{d\}$.

ASP is a multi-agent framework that comprises three LLM modules—(i) Generation, (ii) Scoring, and a (iii) Meta-Judge—along with a domain-specific item retrieval tool and a persistent memory component that retains prior context.
The Generation LLM is responsible for producing recommended items and their corresponding rationales based on user histories. 
For in-domain samples where the ground-truth item $i_{+}^{d}$ is available, the module only generates its corresponding rationale $r_{+}^{d}$. 
We then construct an in-domain candidate set $C^{d}$ of size $M$ by including $i_{+}^{d}$ and randomly sampling the remaining $M$-1 items from the domain-specific item vocabulary $\mathcal{V}^{d}$, excluding $i_{+}^{d}$.
In the cross-domain case, lacking explicit ground-truth and involving an extremely large candidate space, the LLM invokes the retrieval tool (see Appendix~\ref{subsec:asp_tool}) to identify $M$ relevant item candidates (i.e., $C^{\tilde{d}}$) from domains different from the user history’s domain before generating the most persuasive recommendation–rationale pair.

The Scoring LLM evaluates each generated sample in terms of plausibility and relevance using a 7-point Likert scale\footnote{\footnotesize  1: Very Weak – No connection, 2: Weak – Poorly justified, 3: Slightly Weak – Minimal relevance, 4: Neutral – Marginally related, 5: Slightly Strong – Generally aligned, 6: Strong – Well aligned and logical, 7: Very Strong – Highly coherent and contextually perfect.}. 
Samples with scores $<$ 4 are discarded and returned to the Generation stage for refinement, accompanied by a prompt directing the model to regenerate a new sample distinct from the previous one.
The Meta-Judge LLM emulates human post-hoc evaluation by jointly assessing the recommended item, its rationale, and intermediate scores, and outputs a binary validity label (True/False) based on overall consistency.
When marked as False, they are sent back to the Generation stage for regeneration.
The Meta-Judge LLM achieved 75.0\% agreement with human majority-vote labels, with statistically significant chance-corrected agreement.
Note that the three modules use different LLMs—\texttt{GPT-4.1} for generation, \texttt{Gemma-3-27B-it} for scoring, and \texttt{GPT-4.1-mini} for meta-judging—forming a diversified reasoning ensemble.
Detailed descriptions of ASP, including tool specifications, operational costs, and human validation protocols, are provided in Appendix~\ref{sec: human_eval_protocol}.

Finally, given the initial in-domain dataset $(I^{d}, i_{+}^{d})$, our ASP generates two types of datasets for each user:
\circled{1} an \textbf{in-domain ground-truth sample} 
$\mathcal{S}^{d}=\{(\hlred{I^{d}}, \hlred{C^{d}}, \hlred{i_{+}^{d}}, \hlred{r_{+}^{d}})\}$, 
and 
\circled{2} a \textbf{cross-domain pseudo-labeled sample} 
$\mathcal{S}^{\tilde{d}}=\{(\hlred{I^{d}}, \hlblue{C^{\tilde{d}}}, \hlblue{i_{+}^{\tilde{d}}}, \hlblue{r_{+}^{\tilde{d}}})\}$.

One may argue that ASP itself could serve as a highly accurate cross-domain recommender for non-overlapping users, since it directly generates both recommended items and rationales. 
However, ASP relies on multiple frontier-scale LLMs, retrieval and memory access, and iterative retry mechanisms, making its inference latency and cost impractical for online deployment. 
We therefore use ASP only as an offline pseudo-label construction pipeline: it generates high-quality cross-domain supervision once, which is then used to train a smaller LLM specialized for efficient recommendation serving.
The average ASP generation cost is approximately \$0.023 per sample, making the one-time construction of 150K pseudo-labeled samples practically manageable.
After deployment, the served model is continually updated using newly collected feedback from real non-overlapping users, which serves as cross-domain supervision and makes the initial ASP construction cost reasonable in practice.
This is also the strategy adopted in our real-world service: ASP is used offline for supervision generation, while the smaller recommender trained with our proposed CURE framework is used for online serving and continual updates.
We provide the detailed cost and deployment breakdown in Appendix~\ref{app:asp_efficiency}.

    \begin{figure*}[]
    \begin{center}
    \includegraphics[width=0.99\linewidth]{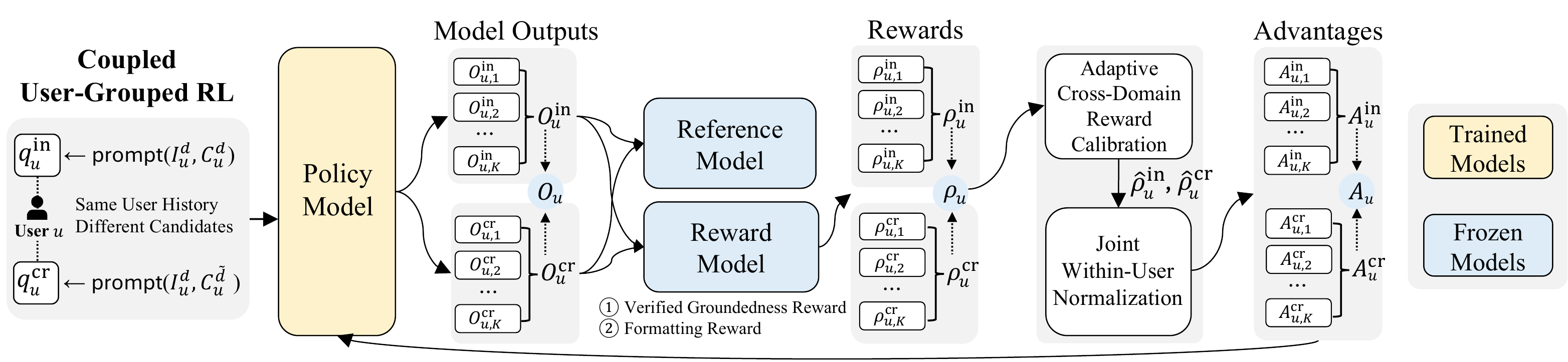}
    \end{center}
    \vspace{-0.1cm}
\caption{Overview of Coupled User-Grouped Reinforcement Learning (CURE)}
    \label{fig:overall_model}
    \end{figure*}

\subsection{Coupled User-Grouped Reinforcement Learning} \label{subsec:cure}
\vspace{-0.2cm}
In recommendation tasks, reinforcement-learning-based alignment is typically applied after supervised fine-tuning (SFT) on recommendation-specific training data.
Using the previously constructed dataset of \textbf{in-domain sample}  $\mathcal{S}^{d}=\{(I^{d}, C^{d}, i_{+}^{d}, r_{+}^{d})\}$, we created instruction data for this task by prompting the model to generate both the rationale  $r_{+}^{d}$  and the next item  $i_{+}^{d}$, given the user history  $I^{d}$.
Details of SFT are provided in Appendix~\ref{sec:sft}.

Cross-domain samples generated by ASP should be aligned with the corresponding in-domain ground-truth signals from the same user, enabling the transfer of useful cross-domain information while stabilizing learning via reliable in-domain signals in the non-overlapping user scenario.
Reinforcement Learning with Verifiable Rewards (RLVR) is well suited for enforcing this alignment, as it relies solely on reward-based feedback and iteratively refines outputs to satisfy in- and cross-domain consistency constraints~\cite{shao2024deepseekmath, guo2025deepseek}.
Building on this, as shown in Fig.~\ref{fig:overall_model}, we propose coupled user-grouped reinforcement learning (CURE), an RLVR-based method implemented with Group Relative Policy Optimization (GRPO), which anchors each update on a shared user history and aggregates in-domain ground-truth and cross-domain ASP-generated pseudo item rewards within each user group.

\vspace{-0.1cm}
\subsubsection{Training Process}
\vspace{-0.1cm}
Using the in- and cross-domain samples, we construct two prompts that share the same anchor history for a given user~$u$: $q^{\text{in}}_{u} = \texttt{prompt}(I^{d}_{u}, C^{d}_{u}), q^{\text{cr}}_{u} = \texttt{prompt}(I^{d}_{u}, C^{\tilde{d}}_{u}).$
For each prompt associated with user~$u$, GRPO samples a group of $K$ outputs from the old policy~$\pi_{\theta_{\text{old}}}$: $O^{\text{in}}_{u} = \{o_{u,1}^{\text{in}}, \dots, o_{u,K}^{\text{in}}\}, O^{\text{cr}}_{u} = \{o_{u,1}^{\text{cr}}, \dots, o_{u,K}^{\text{cr}}\}.$
Each output $o_{u,k} = (\hat{r}_{u,k}, \hat{i}_{u,k})$ consists of a generated rationale $\hat{r}_{u,k}$ and a recommended item $\hat{i}_{u,k}$.
Our key design is to merge in- and cross-domain outputs into a single \textbf{user-level group}, $O_{u} = O^{\text{in}}_{u} \cup O^{\text{cr}}_{u}$, such that all outputs derived from the same anchor history $I^{d}_{u}$ are jointly optimized within the same mini-batch.
We optimize the LLM parameters $\theta$ using a user-level coupled GRPO objective:
\begin{equation}
\label{equation:grpo_obj}
\begin{split}
&\mathcal{J}_{\text{coupled GRPO}}(\theta) \scalebox{0.96}{$
= \frac{1}{|O_{u}|} \sum_{o_{j} \in O_{u}}  \frac{\pi_\theta(o_{u,j} \mid q^{T(o_{u,j})}_{u})}{\pi_{\theta_{\text{old}}}(o_{u,j} \mid q^{T(o_{u,j})}_{u})} A_{u,j}^{T(o_{u,j})} $},
\end{split}
\end{equation}

where $o_j$ denotes the $j$-th element in an arbitrary ordering of the pooled in- and cross-domain outputs for a specific user $u$, and $T(o_j)\in\{\text{in},\text{cr}\}$ denotes the scenario type associated with $o_j$.
For analytical convenience, Eq.~\ref{equation:grpo_obj} omits auxiliary components of vanilla GRPO, such as clipping.

To compute the advantage $A_{u,j}^{T(o_j)}$, we evaluate a reward $\rho_{u,j}$ for each sampled output $o_{u,j}$ in the user group, where the reward function is described in detail in Section~\ref{subsubsec:reward}.
Since in-domain rewards are computed from observed ground-truth signals with high reliability, whereas cross-domain rewards are derived from noisier pseudo supervision, their reward distributions—and hence raw scales—can differ.
To prevent this mismatch from biasing the shared within-user normalization, we apply a lightweight training-time calibration to cross-domain rewards.

\noindent\textbf{Adaptive Cross-Domain Reward Calibration.}
For each user group, we compute empirical moments (i.e., mean and standard deviation) of in- and cross-domain rewards,
$(\mu^{\text{in}},\sigma^{\text{in}})$ and $(\mu^{\text{cr}},\sigma^{\text{cr}})$, respectively.
We then define adaptive calibration coefficients $a := \frac{\sigma^{\text{in}}}{\sigma^{\text{cr}}+\epsilon}, b := \mu^{\text{in}} - a\,\mu^{\text{cr}}$
and transform each cross-domain reward $\rho_{u,j}^{\text{cr}}$ into $\hat{\rho}_{u,j}^{\text{cr}} := a\,\rho_{u,j}^{\text{cr}}+b,$

where in-domain rewards are kept unchanged, i.e., $\hat{\rho}_{u,j}^{\mathrm{in}} := \rho_{u,j}^{\mathrm{in}}$.
This transformation aligns the first two moments of cross-domain rewards to those of in-domain rewards, so that joint within-user normalization compares signals on a compatible scale.

\noindent\textbf{Joint Within-User Normalization.}
We then normalize the calibrated rewards within each user group, following GRPO: $A_{u,j}:=\frac{\hat{\rho}_{u,j}-\operatorname{mean}(\hat{\boldsymbol{\rho}}_{u})}{\operatorname{std}(\hat{\boldsymbol{\rho}}_{u})+\varepsilon}, \;  \hat{\boldsymbol{\rho}}_{u}:=\hat{\boldsymbol{\rho}}^{\text{in}}_{u}\cup \hat{\boldsymbol{\rho}}_{u}^{\text{cr}}.$
This user-grouped normalization explicitly couples in- and cross-domain samples, anchoring cross-domain updates to reliable in-domain signals rather than treating them as an independent auxiliary task.
Accordingly, we enforce this coupling during training by grouping in- and cross-domain samples from the same user.
This design induces explicit coupling, since when in- and cross-domain samples are standardized together via $\mu_{u}=\operatorname{mean}(\hat{\boldsymbol{\rho}}_{u})$ and $\sigma_{u}=\operatorname{std}(\hat{\boldsymbol{\rho}}_{u})$, the standardized advantage $A_{u,j}$ of any sample depends on all rewards in the same user group.
For $|O_{u}|\ge 2$, $\sigma_{u}>0$ and $\varepsilon=0$, the Jacobian entry (i.e., the partial derivative) of $A_{u,j}$ with respect to the calibrated reward $\hat{\rho}_{u,k}$ is

\begin{equation}
\frac{\partial A_{u,j}}{\partial \hat{\rho}_{u,k}}
=
\frac{\mathbb{I}[j=k]-\frac{1}{|O_{u}|}}{\sigma_{u}}
-\frac{(\hat{\rho}_{u,j}-\mu_{u})(\hat{\rho}_{u,k}-\mu_{u})}{|O_{u}|\,\sigma_{u}^{3}},
\label{eq:coupling_jacobian}
\end{equation}

where $\mathbb{I}[j=k]$ is simply an indicator: it equals $1$ if $k$ is the same sample as $j$, and $0$ otherwise.
Eq.~\eqref{eq:coupling_jacobian} formalizes that, even without any explicit pairwise operation at the dataset or sample level (e.g., concatenation or direct cross-task pairing) between in- and cross-domain tasks, CURE creates a relational training signal: changing cross-domain rewards changes in-domain advantages, hence changes the effective in-domain gradient coefficients in Eq.~\eqref{equation:grpo_obj}.
We train the model with two custom-designed reward functions tailored to recommendation: (1) Verified Groundedness Reward and (2) Formatting Reward.

\subsubsection{Reward Design} \label{subsubsec:reward}
\vspace{-0.2cm}
\noindent\textbf{\circled{1} Verified Groundedness Reward} ($\rho^{\text{vg}}_{u}$): 
The $j$-th output $o_{u,j} \in O_{u}$ contains a recommended item $\hat i_{u,j}$ and a rationale $\hat r_{u,j}$.
We compute an item-matching indicator: $\mathbb{I}\big[\hat i_{u,j} = i_{+}\big]$, where $i_{+}$ denotes the available supervision: the ground-truth next item $i_{+}^{d}$ for in-domain samples, or the ASP pseudo-label $i_{+}^{\tilde{d}}$ for cross-domain samples.
This design anchors learning to verifiable supervision, with rewards defined as a binary indicator of exact item matching—using ground-truth targets for in-domain samples and pseudo-labeled targets for cross-domain samples.

\noindent\textbf{\circled{2} Formatting Reward} ($\rho^{\text{fmt}}_{u}$):
This reward assigns a binary signal indicating whether the generated output contains both a recommended item and its rationale in the required tagged format (i.e., $\texttt{<item>}$ $\text{recommend item}$ $\texttt{</item>}$ $\texttt{<think>}$ $\text{rationale}$ $\texttt{</think>}$).

\vspace{-0.1cm}
\noindent\textbf{\circled{3} Final Reward.}
We define the final reward function as $\rho_{u,j} =\rho^{\text{vg}}_{u,j} + \rho^{\text{fmt}}_{u,j}$, where $\rho_{u,j}$ is further calibrated if $o_{u,j}\in O^{\text{cr}}_{u}$ before computing the joint normalized advantage.

\section{Theoretical Analysis: In-Domain–Anchored Pseudo Cross-Domain Updates}
\label{sec:theo_anal}
\vspace{-0.2cm}
While ASP provides valuable cross-domain supervision, pseudo labels are inherently imperfect in the non-overlapping user scenarios. 
To address this, our method computes GRPO advantages using user-specific mean and variance over both in- and cross-domain rewards.
This coupled normalization contrasts with vanilla (uncoupled) GRPO, which normalizes advantages independently per sample using cross-domain rewards only. 
Our analysis isolates the common mean-shift component induced by noisy pseudo rewards and shows that user-level coupling attenuates this component.

\vspace{-0.3cm}
\subsection{A Simple Noise Model for Pseudo Rewards} \label{subsection:noise_model}
\vspace{-0.1cm}
Let $n_{\mathrm{in}} := |O_u^{\mathrm{in}}|$, $n_{\mathrm{cr}} := |O_u^{\mathrm{cr}}|$, and $N := n_{\mathrm{in}} + n_{\mathrm{cr}}$.
We denote the set of in-domain outputs for user $u$ as
$
O_u^{\mathrm{in}} := \{o_{u,1}^{\mathrm{in}}, \dots, o_{u,n_{\mathrm{in}}}^{\mathrm{in}}\},
$
and the set of cross-domain outputs as
$
O_u^{\mathrm{cr}} := \{o_{u,1}^{\mathrm{cr}}, \dots, o_{u,n_{\mathrm{cr}}}^{\mathrm{cr}}\}.
$
We introduce an unobserved \emph{oracle reward} $(\rho_k)^\star$, which represents the ideal reward value aligned with the ground-truth labels and is used solely for theoretical analysis.
For in-domain outputs, rewards are computed from ground-truth labels and thus coincide with the oracle reward:
$
\rho_{u,k}^{\mathrm{in}} = (\rho_{u,k}^{\mathrm{in}})^\star, \; k \in \{ 1,\dots,n_{\mathrm{in}}\}.
$
For cross-domain outputs, rewards rely on ASP-generated pseudo supervision and are inherently noisy, since the pseudo labels are imperfect proxies of the oracle reward: $\rho_{u,j}^{\mathrm{cr}} = (\rho_{u,j}^{\mathrm{cr}})^\star + \varepsilon_j,\; j \in \{ 1,\dots,n_{\mathrm{cr}}\},$ where $\mathbb{E}[\varepsilon_j]=0$ and $\mathrm{Var}(\varepsilon_j)\le \sigma_\varepsilon^2$.

\vspace{-0.1cm}
\subsection{Coupled vs.\ Uncoupled (Vanilla GRPO) Gradient}

The GRPO objective yields the following gradients:

\vspace{-0.6cm}
\begin{equation}
\label{equation:grpo_gradient}
\begin{split}
&\nabla_{\theta}\mathcal{J}_{\text{GRPO}} = \scalebox{0.9}{$
\frac{1}{K} \sum_{k=1}^{K}  \frac{\pi_\theta(o_{k} \mid q)}{\pi_{\theta_{\text{old}}}(o_{k} \mid q)}  A_{k} \cdot \nabla_{\theta}\text{log}\pi_{\theta}(o_k \mid q)  $}.
\end{split}
\end{equation}
The gradient term \( \nabla_\theta \log \pi_\theta(o_k \mid q) \) adjusts the likelihood of the output \( o_k \); the sign of \( A_k \) determines the update direction, while its magnitude scales the size of the update.

\paragraph{Uncoupled Cross-Domain Statistics (vanilla GRPO).}
Define the cross-domain-only mean over cross-domain rewards:
$
\mu^{\mathrm{cr}}_{u} := \frac{1}{n_{\mathrm{cr}}}\sum_{j=1}^{n_{\mathrm{cr}}}\rho_{u,j}^{\mathrm{cr}},
\;
(\mu^{\mathrm{cr}}_{u})^\star := \frac{1}{n_{\mathrm{cr}}}\sum_{j=1}^{n_{\mathrm{cr}}}(\rho_{u,j}^{\mathrm{cr}})^\star.
$
The uncoupled gradient of GRPO uses $A_{u,j}^{\mathrm{cr}}= (\rho_{u,j}^{\mathrm{cr}} - \mu^{\mathrm{cr}}_{u})/\sigma^{\mathrm{cr}}_{u}$ and can be described as \setlength{\fboxsep}{0pt}\colorbox[HTML]{DAE8FC}{$g_{\mathrm{unc}}(q^{\mathrm{cr}}_{u}):=\mathbb{E}\left[\frac{1}{n_{\mathrm{cr}}}\sum_{j=1}^{n_{\mathrm{cr}}}A_{u,j}^{\mathrm{cr}} \, \Delta_{u,j}^{\mathrm{cr}}\right]$}, where $\Delta_{u,j}^{\mathrm{cr}} = \nabla_\theta \log \pi_\theta(o_{u,j}^{\mathrm{cr}}| q^{\mathrm{cr}}_{u}).$
The importance ratio
$\frac{\pi_\theta(o_{u,j} \mid q^{\mathrm{cr}}_u)}{\pi_{\theta_{\text{old}}}(o_{u,j} \mid q^{\mathrm{cr}}_u)}$ is omitted (Eq.~\ref{equation:grpo_gradient}), as it does not affect the directional analysis of the gradient and is unnecessary for the stability and variance arguments considered.

\vspace{-0.2cm}
\paragraph{Coupled User-Grouped Statistics.}
Define user-grouped mean over in- and cross-domain rewards:
$
\mu^{\text{in+cr}}_{u} := \frac{1}{N}\sum_{k=1}^{N}\rho_{u,k},
\;
(\mu^{\text{in+cr}}_{u})^\star := \frac{1}{N}\sum_{k=1}^{N}\rho_{u,k}^\star,
$
where $\rho_{u,k}^\star=\rho_{u,k}$ for $k\in \{1,...,n_{\text{in}}\}$ and $\rho_{u,j}^\star=(\rho_{u,j}^{\mathrm{cr}})^\star$ for $j\in \{1,...,n_{\text{cr}}\}$.
In addition, $\sigma^{\text{in+cr}}_{u}$ denotes the user-grouped standard deviation of in- and cross-domain rewards.
CURE employs the joint-normalized advantage of the cross-domain sample $A_{u,j}:=(\rho_{u,j}^{\mathrm{cr}}-\mu^{\text{in+cr}}_{u})/\sigma^{\text{in+cr}}_{u}$ and its gradient term is described as
\setlength{\fboxsep}{0pt}\colorbox[HTML]{DAE8FC}{$
g_{\mathrm{cpl}}(q^{\mathrm{cr}}_{u})
:=
\mathbb{E}\!\left[
\frac{1}{n_{\mathrm{cr}}}\sum_{j=1}^{n_{\text{cr}}}
A_{u,j}\Delta_{u,j}^{\mathrm{cr}}
\right]
$}.

\vspace{-0.2cm}
\subsection{Anchoring Effect: Mean-Noise Attenuation}

\vspace{-0.1cm}
In our analysis, the \emph{mean shift} refers to the deviation between the empirical normalization mean $\mu$ computed from noisy pseudo rewards and its oracle counterpart $\mu^\star$ (i.e., $\mu - \mu^{\star}$).
This deviation induces a common bias term in all normalized advantages:
\begin{equation}
A_j
\;=\;
\frac{\rho_j-\mu}{\sigma}
\;=\;
\frac{\rho_j-\mu^\star}{\sigma}
\;-\;
\underbrace{\frac{\mu-\mu^\star}{\sigma}}_{\setlength{\fboxsep}{0.87pt}\colorbox[HTML]{DAE8FC}{\text{\small\text{mean-shift}}}},
\label{eq:mean_shift_advantage}
\end{equation}
The mean-shift term $(\mu-\mu^\star)$ is the portion of the normalized advantage that arises solely from replacing the oracle mean by the noisy mean.
As a result, noise in pseudo rewards can systematically bias policy gradients and destabilize updates.
Under the noise model in Section~\ref{subsection:noise_model},
we can describe the uncoupled and coupled mean-shifts as
$
b^{\mathrm{unc}}_{u}:=\mu^{\mathrm{cr}}_{u} - (\mu^{\mathrm{cr}}_{u})^\star
=
\frac{1}{n_{\mathrm{cr}}}\sum_{j=1}^{n_{\text{cr}}}\varepsilon_j,
$
and
$
b^{\mathrm{cpl}}_{u}=\mu^{\text{in+cr}}_{u} - (\mu^{\text{in+cr}}_{u})^\star
=
\frac{1}{N}\sum_{j=1}^{n_{\text{cr}}}\varepsilon_j,
$
respectively.
Thus, coupling reduces the mean-shift noise by averaging the same cross-domain noise over a larger set ($N\geq n_{\text{cr}}$).

\begin{lemma}[Mean-noise attenuation via coupling]
\label{lem:mean_attenuation_main}
Assume $\{\varepsilon_j\}_{j\in \{1,...,n_{\text{cr}}\}}$ are independent with $\mathbb{E}[\varepsilon_j]=0$ and $\mathrm{Var}(\varepsilon_j)\le\sigma_\varepsilon^2$.
Then
$
\mathrm{Var}\!\big(b^{\mathrm{cpl}}_{u}\big)
=
\Big(\frac{n_{\mathrm{cr}}}{N}\Big)^2
\mathrm{Var}\!\big(b^{\mathrm{unc}}_{u}\big).
$
\end{lemma}
\vspace{-0.2cm}
Lemma~\ref{lem:mean_attenuation_main} shows that when we normalize in- and cross-domain rewards jointly within each user, the \emph{variance} of the mean-shift induced by cross-domain pseudo rewards is scaled down by a factor of $(n_{\mathrm{cr}}/N)^2$ compared to the uncoupled vanilla GRPO case.

\begin{lemma}[Pooled standard deviation lower bound]
\label{lem:pooled_std_lower_bound}
Let $\sigma^{\mathrm{cr}}_{u}$ and $\sigma^{\mathrm{in+cr}}_{u}$ denote the population standard deviations of the cross-domain rewards and the combined in-domain/cross-domain rewards for user $u$, respectively.
Define
$
\alpha= \frac{n_{\mathrm{cr}}}{N},
$
where $n_{\mathrm{cr}}$ and $N$ denote the number of cross-domain rewards and total rewards, respectively.
Then
$
\left(\sigma^{\mathrm{in+cr}}_{u}\right)^2
\geq
\alpha
\left(\sigma^{\mathrm{cr}}_{u}\right)^2.
$
\end{lemma}

\vspace{-0.4cm}
\subsection{Stability: Reduced Update Perturbation}
\label{sec:theo_stability}
\vspace{-0.2cm}
\begin{theorem}[Coupling reduces sensitivity to pseudo-reward mean noise]
\label{thm:stability_main}
Consider the advantage portion of the cross-domain policy update induced solely by the mean-shift term:
\vspace{-0.15cm}
\[
U(b,\sigma)
=
\frac{1}{n_{\mathrm{cr}}}
\sum_{j=1}^{n_{\text{cr}}}
\frac{\mu-\mu^{\star}}{\sigma}
\Delta_j^{\mathrm{cr}}
=
\frac{1}{n_{\mathrm{cr}}}
\sum_{j=1}^{n_{\text{cr}}}
\frac{b}{\sigma}
\Delta_j^{\mathrm{cr}}.
\]
Under the noise model in Section~\ref{subsection:noise_model}, the definitions of 
$b^{\mathrm{unc}}_u$ and $b^{\mathrm{cpl}}_u$ imply
$
b^{\mathrm{cpl}}_{u}
=
\alpha b^{\mathrm{unc}}_{u},
$
which is the deterministic relation underlying Lemma~\ref{lem:mean_attenuation_main}.
Moreover, Lemma~\ref{lem:pooled_std_lower_bound} gives
$
\left(\sigma^{\mathrm{in+cr}}_{u}\right)^2
\geq
\alpha
\left(\sigma^{\mathrm{cr}}_{u}\right)^2.
$
Therefore, the coupled normalization attenuates the mean-shift--induced update perturbation:
\[
\mathbb{E}\!\left[
\left\|
U(b^{\mathrm{cpl}}_{u},\sigma^{\mathrm{in+cr}}_{u})
\right\|_2^2
\right]
\leq
\alpha
\mathbb{E}\!\left[
\left\|
U(b^{\mathrm{unc}}_{u},\sigma^{\mathrm{cr}}_{u})
\right\|_2^2
\right]
\leq
\mathbb{E}\!\left[
\left\|
U(b^{\mathrm{unc}}_{u},\sigma^{\mathrm{cr}}_{u})
\right\|_2^2
\right].
\]
\end{theorem}

\vspace{-0.2cm}
\noindent
Theorem~\ref{thm:stability_main} conveys the following message.
With user-level coupling, the normalization statistics are anchored to noise-free in-domain rewards, which reduces the mean shift induced by noisy cross-domain rewards.
Moreover, the pooled standard deviation cannot collapse relative to the cross-domain-only standard deviation by more than the factor characterized in Lemma~\ref{lem:pooled_std_lower_bound}.
As a result, the mean-shift--induced update perturbation is attenuated under coupled normalization.
Full proofs are deferred to Appendix~\ref{app:proof_stability}.

\vspace{-0.3cm}
\subsection{Bridge to Experiments}
\vspace{-0.1cm}

\begin{wrapfigure}[8]{r}{0.5\textwidth}  
\vspace{-3.3em} 
  \centering
  \includegraphics[width=0.5\textwidth]{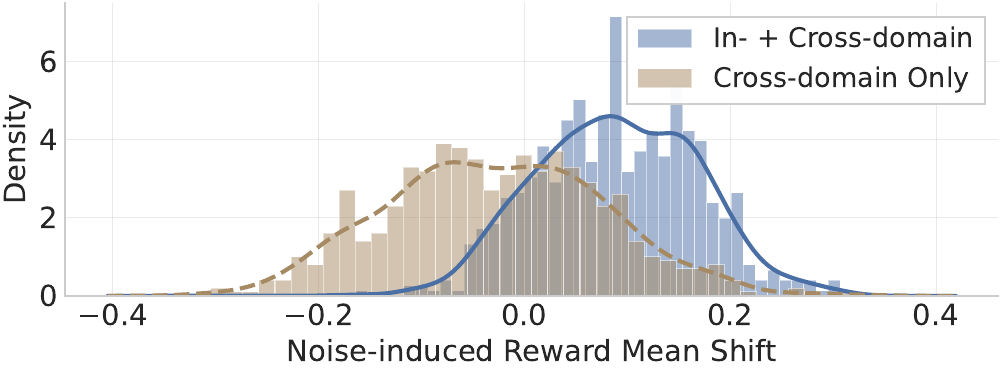}
\caption{
Distribution of per-user mean shift under controlled Gaussian perturbations of ASP-based cross-domain rewards. 
}
  \label{fig:theory_experiment}
\end{wrapfigure}

Since oracle cross-domain rewards are unobservable in the non-overlapping setting, we conduct a controlled perturbation study. Specifically, we treat the original ASP-based cross-domain rewards as reference rewards and inject Gaussian noise $\mathcal{N}(0,1)$ into them, while keeping in-domain rewards unchanged.
For each user, we measure the mean shift under (i) uncoupled cross-domain-only normalization (i.e., vanilla GRPO) and (ii) coupled in- and cross-domain normalization, and visualize their user-wise distributions. 
As shown in Fig.~\ref{fig:theory_experiment}, coupling yields a smaller mean-shift–induced advantage perturbation than uncoupled training, reflecting a consistently reduced variance of the mean shift. 
This indicates that noise-free in-domain rewards anchor user-level normalization and suppress the propagation of pseudo-reward noise.
\vspace{-0.3cm}
\section{Empirical Analysis}
\vspace{-0.3cm}
In this section, we address the following research questions:
\setlength{\fboxsep}{0pt}\colorbox[HTML]{DAE8FC}{\textbf{RQ1} (Cross-Domain Performance)}. Does our method achieve superior cross-domain recommendation performance over baselines under non-overlapping user scenario?
\setlength{\fboxsep}{0pt}\colorbox[HTML]{DAE8FC}{\textbf{RQ2} (In-Domain Robustness)}. Does our model improve in-domain recommendation performance?
\setlength{\fboxsep}{0pt}\colorbox[HTML]{DAE8FC}{\textbf{RQ3} (Ablation Study)}. Which design choices within CURE contribute most to the performance gains?
\setlength{\fboxsep}{0pt}\colorbox[HTML]{DAE8FC}{\textbf{RQ4} (Online Impact)}. Does the proposed model improve CTR and CVR compared to production baselines in an online A/B test?
\setlength{\fboxsep}{0pt}\colorbox[HTML]{DAE8FC}{\textbf{RQ5} (Pseudo-Label Reliability)}. How well do ASP pseudo-labels align with the held-out target-domain ground truth under the source-to-target evaluation protocol?

\vspace{-0.25cm}
\subsection{Datasets} \label{subsection:datasets}
\vspace{-0.2cm}
We evaluate on five Amazon Reviews~\citep{hou2024bridging} domains—\textit{Amazon \textbf{Fashion}}, \textit{\textbf{Clothing} Shoes and Jewelry}, \textit{\textbf{Grocery} and Gourmet Food}, \textit{\textbf{Health} and Household}, and \textit{\textbf{CDs} and Vinyl}—and MovieLens 32M~\citep{harper2015movielens} (\textbf{\textit{ml-32m}}), a large-scale movie recommendation benchmark; detailed dataset statistics are in Appendix~\ref{sec:dataset_overall}.
During ASP-based data generation, we construct semantically related domain pairs—such as \setlength{\fboxsep}{0pt}\colorbox[HTML]{DAE8FC}{Fashion $\leftrightarrow$ Clothing}, \setlength{\fboxsep}{0pt}\colorbox[HTML]{DAE8FC}{Grocery $\leftrightarrow$ Health}, and \setlength{\fboxsep}{0pt}\colorbox[HTML]{DAE8FC}{CDs $\leftrightarrow$ ml-32m}—and also consider their reversed directions.
Overall, this results in six in-domain (e.g., Fashion $\leftrightarrow$ Fashion) and six cross-domain settings (e.g., Fashion $\leftrightarrow$ Clothing), whose samples are jointly aggregated and used to train the model.

\vspace{-0.3cm}
\subsection{Baselines and Evaluation Settings} \label{subsection:setup}
\vspace{-0.2cm}
We compare our approach with two major classes of baselines: collaborative-filtering-based methods (\textbf{CF-Rec}) and LLM-based recommendation methods. 
For the backbone model, we use \texttt{Gemma-3-4B-it}~\citep{gemma_2025}, considering the efficiency and resource requirements of practical deployment.
Recommendation accuracy is measured under a \textit{leave-one-out} evaluation protocol, where each test candidate set contains the held-out next item along with items that the user has not previously interacted with.
We report standard top-$K$ ranking metrics, including \textit{Hit Ratio} (\textbf{HR}) and \textit{Normalized Discounted Cumulative Gain} (\textbf{NDCG}).
Additional implementation details are provided in Appendix~\ref{sec:implementation_details} to support reproducibility.

\vspace{-0.2cm}
\subsection{Cross-Domain Scenario (R1)} \label{subsebsec: cross_domain_eval}

\begin{wraptable}[7]{r}{8.8cm}
\tiny
\setlength{\tabcolsep}{0.7pt}
\vspace{-5.70em}
\caption{
\textbf{Cross-Domain} Recommendation Results 
}
\centering
\resizebox{8.8cm}{!}{
\setlength{\tabcolsep}{0.8pt}
\renewcommand{\arraystretch}{0.7}
\begin{tabular}{cc|c|c|c|c|c|c|c|c|c|c}
\toprule
\multicolumn{2}{c|}{\textbf{Model}} &
  \multirow{2}{*}{\textbf{\shortstack{Rec\\-SAVER}}} &
  \multirow{2}{*}{\textbf{Rec-R1}} &
  \multirow{2}{*}{\textbf{Intuitor}} &
  \multirow{2}{*}{\textbf{SumRec}} &
  \multirow{2}{*}{\textbf{S-DPO}} &
  \multirow{2}{*}{\textbf{CAPO}} &
  \multirow{2}{*}{\textbf{VUG}} &
  \multirow{2}{*}{\textbf{ALCDR}} &
  \multirow{2}{*}{\textbf{TCPLP}} &
  \multirow{2}{*}{\textbf{CURE}} \\ \cline{1-2}
\multicolumn{1}{c|}{\textbf{\begin{tabular}[c]{@{}c@{}}Domain\\ Pair\end{tabular}}} & 
\textbf{Metric} &  &  &  &  &  &  &  &  &  &  \\ \hline

\multicolumn{1}{c|}{\multirow{3}{*}{\textbf{\begin{tabular}[c]{@{}c@{}}Fashion \\ $\rightarrow$ Clothing\end{tabular}}}} 
& \textbf{HR@1} & 4.40 & 6.73 & 7.18 & 4.53 & 4.79 & 5.82 & 6.80 & \underline{7.80} & 6.40 & \textbf{9.83} \\
\multicolumn{1}{c|}{} 
& \textbf{HR@5} & 17.08 & 19.34 & 15.65 & \underline{22.12} & 17.66 & 18.11 & 19.10 & \textbf{25.00} & 21.50 & \underline{22.12} \\
\multicolumn{1}{c|}{} 
& \textbf{N@5}  & 10.88 & 13.16 & 11.65 & 13.60 & 11.37 & 12.00 & 13.10 & \underline{16.50} & 15.00 & \textbf{16.55} \\ \hline

\multicolumn{1}{c|}{\multirow{3}{*}{\textbf{\begin{tabular}[c]{@{}c@{}}Clothing \\ $\rightarrow$ Fashion\end{tabular}}}} 
& \textbf{HR@1} & 4.40 & 4.51 & 3.59 & 5.73 & 6.37 & \textbf{7.70} & 4.60 & 4.90 & 6.10 & \underline{6.42} \\
\multicolumn{1}{c|}{} 
& \textbf{HR@5} & 17.36 & 17.88 & 9.26 & 18.98 & 18.29 & 17.88 & 17.70 & 18.80 & \underline{20.10} & \textbf{20.25} \\
\multicolumn{1}{c|}{} 
& \textbf{N@5}  & 11.25 & 11.55 & 6.74 & 12.48 & \textbf{15.79} & 13.17 & 11.50 & 12.00 & 12.50 & \underline{13.21} \\ \hline

\multicolumn{1}{c|}{\multirow{3}{*}{\textbf{\begin{tabular}[c]{@{}c@{}}Grocery \\ $\rightarrow$ Health\end{tabular}}}} 
& \textbf{HR@1} & 2.58 & \underline{4.72} & 3.77 & 3.02 & 2.96 & 3.96 & \underline{4.80} & 2.30 & 4.20 & \textbf{5.03} \\
\multicolumn{1}{c|}{} 
& \textbf{HR@5} & 11.64 & 12.77 & 10.31 & 11.64 & 11.76 & 12.52 & \underline{12.90} & 11.60 & 11.20 & \textbf{13.58} \\
\multicolumn{1}{c|}{} 
& \textbf{N@5}  & 7.09 & \underline{8.88} & 7.32 & 7.36 & 7.61 & 8.52 & \textbf{8.90} & 6.80 & 7.60 & 8.08 \\ \hline

\multicolumn{1}{c|}{\multirow{3}{*}{\textbf{\begin{tabular}[c]{@{}c@{}}Health \\ $\rightarrow$ Grocery\end{tabular}}}} 
& \textbf{HR@1} & 4.21 & 4.11 & \underline{7.24} & 4.93 & 3.59 & 4.52 & 4.00 & 4.20 & 5.80 & \textbf{7.65} \\
\multicolumn{1}{c|}{} 
& \textbf{HR@5} & 14.37 & 14.58 & 15.55 & 15.04 & \underline{15.66} & 15.50 & 14.70 & 14.40 & 12.50 & \textbf{16.79} \\
\multicolumn{1}{c|}{} 
& \textbf{N@5}  & 9.49 & 9.23 & \underline{11.69} & 10.25 & 9.70 & 10.23 & 9.30 & 9.50 & 11.60 & \textbf{12.55} \\ 
\bottomrule
\end{tabular}
}
\label{tab:cross_result}
\end{wraptable}

\vspace{-0.2cm}
We evaluate the cross-domain scenario, where a user history from a source domain is given and the goal is to identify the ground-truth next item from a candidate set in a different target domain.
To construct a strictly non-overlapping cross-domain evaluation setting, we select users whose interaction history appears only in the source domain and whose final interaction belongs to the target domain.
We then use the source-domain history as input and the last target-domain item as the cross-domain ground truth for evaluation (details in Appendix~\ref{sec:dataset_overall})\footnote{We exclude MovieLens from this evaluation because it comes from a separate data source with no user overlap with Amazon, making such cross-domain ground-truth construction infeasible.}.
Notably, even in Amazon Reviews, overlapping users are extremely sparse ($<1\%$), and this evaluation is only possible due to the scale of the public dataset; in real-world industrial settings, cross-domain ground truth is almost entirely unavailable.
As shown in Table~\ref{tab:cross_result}, \textbf{our method shows generally strong performance, outperforming most baselines across the majority of domain pairs.}
This setting directly corresponds to cross-sell applications, where histories in one service domain are leveraged to recommend items in another domain to drive additional revenue.

\begin{table*}[] \scriptsize 
\centering
\caption{\textbf{In-domain} performance on \textit{\textbf{Amazon}}. 
Best and second-best results are shown in \textbf{bold} and \underline{underlined}, respectively.
}
\setlength{\tabcolsep}{0.4pt}
\renewcommand{\arraystretch}{1.0}
\label{tab:result_1}
\begin{tabular}{cc|ccc|ccc|ccc|ccc|ccc|ccc}
\toprule
\multicolumn{2}{c|}{\textbf{Domain}}
  & \multicolumn{3}{c|}{\textbf{Fashion}}
  & \multicolumn{3}{c|}{\textbf{Clothing}}
  & \multicolumn{3}{c|}{\textbf{Grocery}}
  & \multicolumn{3}{c|}{\textbf{Health}}
  & \multicolumn{3}{c|}{\textbf{CDs}} 
  & \multicolumn{3}{c}{\textbf{MovieLens}}  
  \\ \midrule
\multicolumn{1}{c|}{\textbf{Types}} & \textbf{Models}
  & HR@1 & HR@5 & N@5
  & HR@1 & HR@5 & N@5
  & HR@1 & HR@5 & N@5
  & HR@1 & HR@5 & N@5 
  & HR@1 & HR@5 & N@5
  & HR@1 & HR@5 & N@5 \\ \midrule
\multicolumn{1}{c|}{} & SASRec
  &2.84     &14.49     &8.53
  &3.37     &16.74     &9.89
  &4.22     &18.39     &11.20
  &2.67     &13.88     &8.15
  &3.26     &16.34     &9.61
  &2.76     &10.24     &6.49 \\
\multicolumn{1}{c|}{} & BERT4Rec
  &1.59     &5.11     &3.39
  &2.19     &12.14     &7.02
  &4.27     &18.97     &11.47
  &2.45     &12.85     &7.53
  &5.34     &22.16     &13.65
  &2.26     &12.84     &7.38  \\
\multicolumn{1}{c|}{} & NextItNet
  &1.76     &6.25     &4.03
  &3.35     &13.75     &8.45
  &2.89     &15.00     &8.97
  &2.70     &13.36     &7.94
  &3.80     &16.20     &9.88
  &2.25     &10.41     &6.24 \\
\multicolumn{1}{c|}{} & SINE
  &2.30     &9.13     &5.69
  &4.71     &19.14     &11.89
  &3.08     &15.11     &8.96
  &2.92     &14.19     &8.43
  &6.03     &26.91     &16.36
  &1.93     &11.60     &6.61 \\
\multicolumn{1}{c|}{} & GRU4Rec
  &3.34     &13.66     &8.46
  &3.12     &13.33     &8.12
  &3.82     &17.13     &10.28
  &3.88     &17.84     &10.84
  &4.29     &24.00     &13.73
  &2.65     &13.07     &7.75 \\
\multicolumn{1}{c|}{} & FOSSIL
  &2.22     &7.27      &4.73
  &3.28     &13.78     &8.43 
  &3.08     &15.02     &8.87 
  &2.92     &15.36     &9.00
  &4.03     &17.61     &10.71 
  &1.89     &11.11     &6.33\\
\multicolumn{1}{c|}{\multirow{-7}{*}{\begin{tabular}[c]{@{}c@{}}CF\\ Rec\end{tabular}}}
 & STAMP
  &2.84     &23.51     &12.76
  &3.45     &13.89     &8.57
  &3.69     &16.80     &10.11
  &2.91     &\underline{19.55}     &10.94
  &6.24     &31.23     &18.73
  &1.94     &9.55      &5.65 \\
\hline

\multicolumn{1}{c|}{} & RecSAVER
  &\underline{12.72}     &39.60     &\underline{26.92}
  &8.09     &26.82     &17.70
  &10.03     &27.92     &\underline{19.48}
  &4.51     &18.29     &11.47
  &10.67     &35.22     &23.18
  &2.23     &11.88     &7.09 \\
\multicolumn{1}{c|}{} & SumRec
  &8.06     &28.65     &18.55
  &3.97     &18.74     &11.82
  &3.84     &15.19     &9.89
  &3.27     &15.10     &9.31
  &6.00     &27.79     &17.07
  &0.79     &7.46      &3.94 \\
\multicolumn{1}{c|}{} & S-DPO
  &5.22     &23.78     &14.38
  &4.16     &19.37     &11.75
  &6.57     &18.47     &12.91
  &2.76     &15.71     &9.28
  &6.70     &29.66     &18.28
  &1.63     &8.02      &4.76 \\
\multicolumn{1}{c|}{} & CAPO
  &9.47     &28.22     &18.87
  &7.11     &23.12     &15.09
  &6.90     &19.47     &13.62
  &4.83     &18.21     &11.73
  &10.08     &28.44     &19.66
  &\underline{2.81}     &\underline{13.13}     &\underline{8.10} \\
\multicolumn{1}{c|}{} & Rec-R1
  &10.16     &34.88     &22.69
  &8.42     &\textbf{32.47}     &\underline{20.74}
  &7.16     &19.96     &14.23
  &2.92     &9.69      &6.45
  &8.71     &32.59     &21.03
  &1.84     &9.73      &5.75 \\
\multicolumn{1}{c|}{} & Intuitor
  &10.76     &\underline{39.65}     &25.11
  &7.43     &29.01     &18.40
  &4.24     &\underline{29.93}     &17.17
  &\underline{6.72}     &19.18     &\underline{13.11}
  &6.48     &\textbf{37.04}     &21.65
  &2.01     &8.49      &5.31 \\
\multicolumn{1}{c|}{} & TWiCERec
  &12.16     &30.49     &21.71
  &5.62     &21.88     &14.06
  &5.65     &17.95     &11.94
  &3.90     &16.64     &10.00
  &6.10     &23.82     &15.00
  &1.57     &7.49      &4.41 \\
\multicolumn{1}{c|}{} & VUG
  &9.70     &28.60     &19.70
  &\underline{8.60}     &19.90     &14.90
  &7.10     &20.10     &14.10
  &3.00     &9.80      &6.60
  &8.80     &32.40     &21.10
  &1.90     &9.80      &5.90 \\
\multicolumn{1}{c|}{} & ALCDR
  &8.00     &29.40     &19.50
  &4.70     &20.20     &13.00
  &8.10     &26.50     &18.00
  &5.20     &15.10     &10.30
  &\underline{12.20}     &31.40     &22.80
  &2.30     &11.90     &7.10 \\
\multicolumn{1}{c|}{} & TCPLP
  &9.40     &33.80     &22.00
  &5.40     &24.50     &15.00
  &\underline{10.90}     &\textbf{31.50}     &\textbf{21.40}
  &4.80     &18.40     &11.60
  &10.90     &35.60     &\underline{23.80}
  &2.70     &13.00     &8.00 \\
\multicolumn{1}{c|}{\multirow{-11}{*}{\begin{tabular}[c]{@{}c@{}}LLM\\ Rec\end{tabular}}}
 & \cellcolor[HTML]{EFEFEF}\textbf{CURE}
  & \cellcolor[HTML]{EFEFEF}\textbf{16.75} & \cellcolor[HTML]{EFEFEF}\textbf{43.12} & \cellcolor[HTML]{EFEFEF}\textbf{30.90}
  & \cellcolor[HTML]{EFEFEF}\textbf{9.47} & \cellcolor[HTML]{EFEFEF}\underline{30.97} & \cellcolor[HTML]{EFEFEF}\textbf{20.80}
  & \cellcolor[HTML]{EFEFEF}\textbf{11.02} & \cellcolor[HTML]{EFEFEF}24.54 & \cellcolor[HTML]{EFEFEF}18.29
  & \cellcolor[HTML]{EFEFEF}\textbf{6.86} & \cellcolor[HTML]{EFEFEF}\textbf{20.91} & \cellcolor[HTML]{EFEFEF}\textbf{14.22} 
  & \cellcolor[HTML]{EFEFEF}\textbf{17.51} & \cellcolor[HTML]{EFEFEF}\underline{36.79} & \cellcolor[HTML]{EFEFEF}\textbf{27.73}
  & \cellcolor[HTML]{EFEFEF}\textbf{3.17} & \cellcolor[HTML]{EFEFEF}\textbf{13.36} & \cellcolor[HTML]{EFEFEF}\textbf{8.19}\\
\bottomrule
\end{tabular}
\end{table*}

\subsection{In-Domain Scenario (R2)}
\vspace{-0.3cm}

In the in-domain scenario, we are given a user history from a source domain and aim to identify the ground-truth next item from a candidate set in the same target domain.
As shown in Table~\ref{tab:result_1}, \textbf{We observe generally consistent in-domain performance gains across most domains compared to competitive CF-Rec and LLM-Rec baselines}. 
While our primary objective is to improve cross-domain recommendation under the non-overlapping user scenario, the results also show that our model remains highly competitive in in-domain recommendation, demonstrating its general applicability.
We further verify backbone robustness by replacing the main backbone with \textsc{Qwen-4B-Instruct-2507}~\citep{qwen3technicalreport}, where CURE remains competitive across both in- and cross-domain settings; detailed results are reported in Section~\ref{app:backbone_robustness}. 
We also evaluate rationale quality using an independent LLM judge over 600 samples, where CURE achieves the highest proportion of high-quality rationales; details are provided in Appendix~\ref{app:rationale_quality}.

\subsection{Ablation Study (R3)}
\vspace{-0.2cm}

\begin{table}[t]
\centering
\scriptsize
\caption{
Ablation study on grouping and calibration strategies in \textbf{cross-domain} recommendation.
The top two methods are highlighted in \textbf{bold} and \underline{underline}, respectively.
}
\setlength{\tabcolsep}{5.9pt}
\renewcommand{\arraystretch}{1.2}
\label{tab:ablation_group_calibration}
\begin{tabular}{l|cc|cc|cc|cc}
\toprule
\multirow{2}{*}{\textbf{Domains / Types}} 
& \multicolumn{2}{c|}{\textbf{Fashion $\rightarrow$ Clothing}}
& \multicolumn{2}{c|}{\textbf{Clothing $\rightarrow$ Fashion}}
& \multicolumn{2}{c|}{\textbf{Grocery $\rightarrow$ Health}}
& \multicolumn{2}{c}{\textbf{Health $\rightarrow$ Grocery}} \\
\cline{2-9}
& \textbf{HR@1} & \textbf{NDCG@5}
& \textbf{HR@1} & \textbf{NDCG@5}
& \textbf{HR@1} & \textbf{NDCG@5}
& \textbf{HR@1} & \textbf{NDCG@5} \\
\midrule

(A) Base
& 3.33 & 5.62
& 2.43 & 4.17
& 2.45 & 4.93
& 2.31 & 4.89 \\

(B) Only SFT
& 6.34 & 14.70
& 3.70 & 10.82
& \underline{4.59} & \textbf{8.99}
& 6.93 & 10.89 \\

(C) GRPO with In-Domain
& 8.41 & 14.41
& 4.11 & 10.51
& 4.40 & 6.63
& 5.34 & 10.22 \\

(D) Ungrouped+No Calibration
& 6.73 & 13.16
& 4.51 & \underline{11.55}
& 3.71 & 6.13
& 4.11 & 9.23 \\

(E) Grouped+No Calibration
& \underline{7.37} & \underline{16.51}
& \underline{6.31} & 10.15
& \underline{4.53} & 6.45
& \underline{6.52} & \underline{10.40} \\

\cellcolor[HTML]{EFEFEF}\textbf{(F) Grouped+Calibration}
& \cellcolor[HTML]{EFEFEF}\textbf{9.83} 
& \cellcolor[HTML]{EFEFEF}\textbf{16.55}
& \cellcolor[HTML]{EFEFEF}\textbf{6.42} 
& \cellcolor[HTML]{EFEFEF}\textbf{13.21}
& \cellcolor[HTML]{EFEFEF}\textbf{5.03} 
& \cellcolor[HTML]{EFEFEF}\underline{8.08} 
& \cellcolor[HTML]{EFEFEF}\textbf{7.65} 
& \cellcolor[HTML]{EFEFEF}\textbf{12.55} \\

\bottomrule
\end{tabular}
\end{table}

\begin{wrapfigure}[8]{r}{0.47\textwidth}  
\vspace{-1.1em} 
  \centering
  \includegraphics[width=0.47\textwidth]{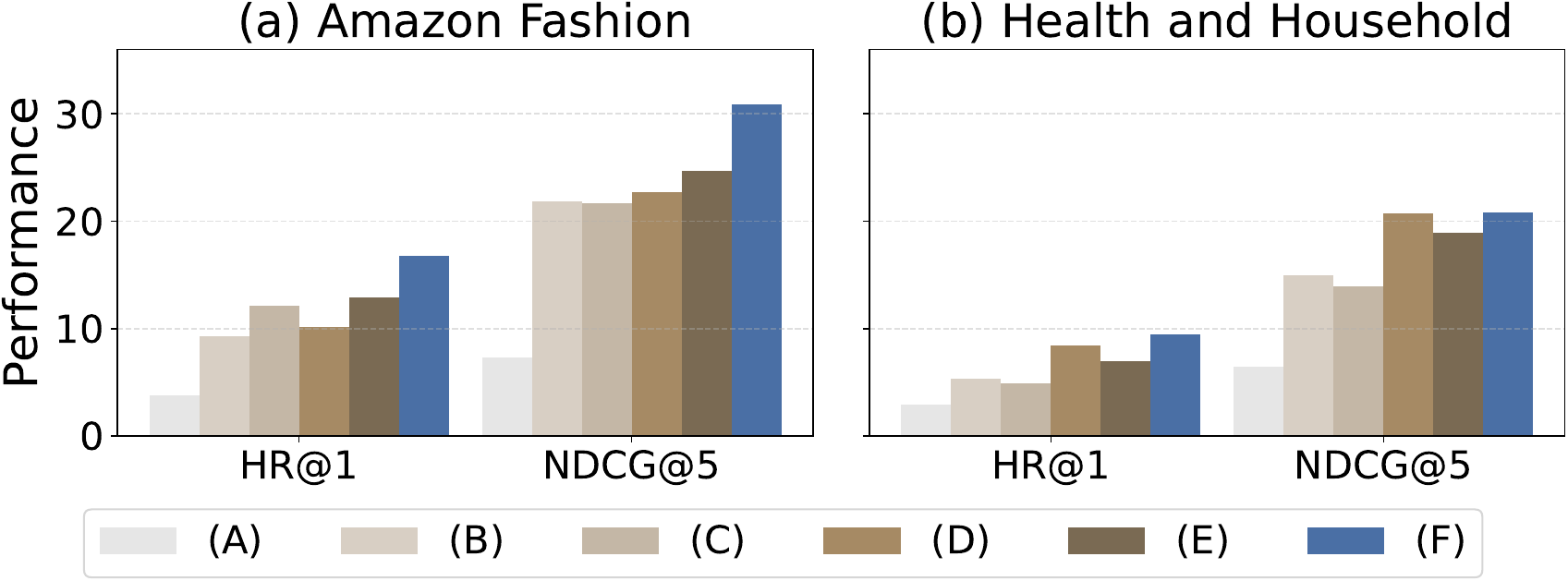}
\caption{
Comparison of \textbf{in-domain} recommendation performance across model variants
}
  \label{fig:ablation}
\end{wrapfigure}

As shown in Fig.~\ref{fig:ablation} and Table~\ref{tab:ablation_group_calibration}, we conduct ablation studies to isolate the contribution of CURE in both in-domain and cross-domain settings.
We compare six variants:
(A) \textbf{Base} (\texttt{Gemma-3-4B-it});
(B) \textbf{+SFT} (Base fine-tuned with SFT on in-domain data);
(C) \textbf{+SFT+GRPO (in-domain only)} (GRPO applied using only in-domain samples);
(D) \textbf{+SFT+GRPO (in+cross, ungrouped, no calibration)} (GRPO using both in-domain and ASP-generated cross-domain samples without user-level grouping);
(E) \textbf{+SFT+GRPO (in+cross, grouped, no calibration)} (GRPO with user-level grouping but without adaptive reward calibration);
and (F) \textbf{Ours (in+cross, grouped, calibration)}.

\noindent\textbf{(1) Recommendation-oriented adaptation is essential.}
The Base model (A) is consistently outperformed by all recommendation-adapted variants, demonstrating that additional training aligned with recommendation objectives is necessary beyond general-purpose instruction tuning.

\noindent\textbf{(2) Reward-based RL generally provides additional gains beyond SFT.}
Variants with GRPO (C--F) generally improve over SFT-only training (B), although the gains are not uniform across all cases.
This suggests that directly optimizing recommendation rewards can complement SFT: while SFT improves format adherence, GRPO further encourages outputs that match the target item, often leading to better top-$k$ recommendation performance.

\noindent\textbf{(3) Cross-domain pseudo supervision yields limited and inconsistent gains under naive mixing.}
Adding ASP-generated cross-domain samples (D) yields limited and inconsistent gains over single-domain-only RL (C), with C sometimes performing better in both in- and cross-domain settings.

\noindent\textbf{(4) User-level grouping is beneficial.}
User-level grouping (E) generally improves over the ungrouped variant (D) in both in- and cross-domain settings.
This trend is consistent with our theoretical analysis, which shows that user-level coupling anchors noisy cross-domain updates to reliable in-domain signals, thereby attenuating the effect of pseudo-reward noise and stabilizing optimization.

\noindent\textbf{(5) Joint calibration and normalization complete CURE.}
By further incorporating adaptive reward calibration and joint within-user normalization, our full method (F) achieves the largest and most consistent gains.
This confirms that CURE’s effectiveness stems not only from grouping samples by user, but from explicitly calibrating cross-domain rewards against reliable in-domain signals.

We further provide an extended ablation study on ASP submodules in Appendix~\ref{app:asp_submodule_ablation}. 
Across the reported settings, adding the Meta-Judge improves the average HR@1 from 9.8 to 16.8 (Amazon Fashion), suggesting that it helps improve the reliability of ASP-generated supervision.

\begin{wraptable}[5]{r}{7.4cm}
\scriptsize
\setlength{\tabcolsep}{1.6pt}
\vspace{-2.90em}
\caption{
Online A/B Test Results
}
\centering
    \resizebox{7.4cm}{!}{
    \setlength{\tabcolsep}{1.1pt}
    \renewcommand{\arraystretch}{0.7}

\begin{tabular}{c|c|c|c|c|c}
\toprule
\textbf{Model}       & \textbf{\# Impression} & \textbf{\# Clicks} & \textbf{CTR} & \textbf{CVR} & \textbf{Latency} \\ \midrule
\textbf{Popularity}       & 243.95K              & 22.86K          &  9.37\% &  1.55\% &  ~94ms/call               \\
\textbf{ML model}      &   177.44K            &  16.03K         &  9.04\% & 1.93\%  & ~120ms/call              \\
\textbf{GRPO}      &   9.55K            &  1.23K         &  12.88\% & 1.59\%  & ~132ms/call              \\
\cellcolor[HTML]{EFEFEF}\textbf{Ours}             &  \cellcolor[HTML]{EFEFEF}112.77K             &  \cellcolor[HTML]{EFEFEF} 15.86K        &  \cellcolor[HTML]{EFEFEF}14.07\% & \cellcolor[HTML]{EFEFEF} 2.90\% &  \cellcolor[HTML]{EFEFEF}~138ms/call               \\ \bottomrule
\end{tabular}
}
\label{tab:online_ab}
\end{wraptable}

\vspace{-0.3cm}
\subsection{Online A/B Test (R4)} \label{subsection: online}
\vspace{-0.3cm}
We deployed our model in a real-world production environment and conducted an online A/B test from August to December 2025.
As baselines, we considered a popularity-based control, a traditional machine learning (ML) model, and a vanilla GRPO-based model.
Users were assigned via stable user-level hash randomization, with comparable populations and identical routing logic across models, while LLM-Rec traffic was limited due to current computational cost.
As shown in Table~\ref{tab:online_ab}, our model achieved a +9.24\% CTR lift over the GRPO-based LLM-Rec.
The CTR gain is statistically reliable under a one-sided two-proportion $z$-test ($Z = 3.20$, $p<0.001$), and the 95\% confidence interval for the CTR gap is [0.48\%, 1.88\%].
\textbf{Notably, this online test was conducted on real non-overlapping users across diverse service domains.}
These results demonstrate that our model delivers robust gains under real production constraints, supporting its suitability for real-world deployment.
Further details are provided in Appendix~\ref{sec:ab_test_detail}.

\vspace{-0.3cm}
\subsection{Study on Pseudo-Label Reliability of ASP (R5)} \label{subsection:pseudo_label_reliability}
\vspace{-0.2cm}

We evaluate ASP-generated cross-domain pseudo-labels using the same source-to-target protocol as in Section~\ref{subsebsec: cross_domain_eval}.
ASP receives only source-domain user histories and target-domain candidates, and is considered correct if its final output after generation, scoring, and meta-judging matches the held-out target item.
ASP achieves meaningful HR@1 scores under this challenging cross-domain setting: 25.00\% for Fashion$\rightarrow$Clothing, 14.88\% for Clothing$\rightarrow$Fashion, 17.65\% for Grocery$\rightarrow$Health, and 31.43\% for Health$\rightarrow$Grocery.
These results indicate that ASP provides reliable cross-domain pseudo-labels, supporting its use as a teacher for CURE; Table~\ref{tab:cross_result} reports the same-protocol comparison.

\subsection{Backbone Robustness Analysis}
\label{app:backbone_robustness}

To examine whether the performance gains of CURE are tied to a single backbone, we conduct an additional backbone robustness study using \textsc{Qwen-4B-Instruct-2507}~\citep{qwen3technicalreport} in addition to the \textsc{gemma-3-4b-it}~\citep{gemma_2025} backbone used in the main experiments.
Across both cross-domain and in-domain settings, CURE remains consistently competitive and often outperforms Rec-SAVER and Rec-R1 under both backbone choices.
This suggests that the effectiveness of CURE is not limited to a specific LLM backbone.

\begin{table}[t]
\centering
\scriptsize
\caption{
Cross-domain backbone robustness results.
For each domain pair and backbone, the best result among the compared methods is highlighted in \textbf{bold}.
}
\label{tab:backbone_cross_domain}
\setlength{\tabcolsep}{9.6pt}
\renewcommand{\arraystretch}{0.9}
\begin{tabular}{ll|cc|cc|cc}
\toprule
\multirow{2}{*}{\textbf{Cross-Domain Pair}} 
& \multirow{2}{*}{\textbf{Backbone}}
& \multicolumn{2}{c|}{\textbf{Rec-SAVER}}
& \multicolumn{2}{c|}{\textbf{Rec-R1}}
& \multicolumn{2}{c}{\textbf{CURE}} \\
\cline{3-8}
& & \textbf{HR@5} & \textbf{NDCG@5}
  & \textbf{HR@5} & \textbf{NDCG@5}
  & \textbf{HR@5} & \textbf{NDCG@5} \\
\midrule

Fashion $\rightarrow$ Clothing & Qwen
& 21.9 & 16.9
& 22.5 & 14.1
& \textbf{27.9} & \textbf{17.4} \\

Fashion $\rightarrow$ Clothing & Gemma
& 17.1 & 10.9
& 19.3 & 13.2
& \textbf{22.1} & \textbf{16.6} \\

Clothing $\rightarrow$ Fashion & Qwen
& 17.0 & 12.4
& 17.2 & 12.0
& \textbf{20.6} & \textbf{12.5} \\

Clothing $\rightarrow$ Fashion & Gemma
& 17.4 & 11.3
& 17.9 & 11.6
& \textbf{20.3} & \textbf{13.2} \\

Grocery $\rightarrow$ Health & Qwen
& 14.7 & 10.1
& 16.2 & 10.8
& \textbf{21.9} & \textbf{12.2} \\

Grocery $\rightarrow$ Health & Gemma
& 11.6 & 7.1
& 12.8 & 8.9
& \textbf{13.6} & \textbf{8.9} \\

Health $\rightarrow$ Grocery & Qwen
& 22.5 & 16.1
& 21.6 & 16.0
& \textbf{26.9} & \textbf{17.1} \\

Health $\rightarrow$ Grocery & Gemma
& 14.4 & 9.5
& 14.6 & 9.2
& \textbf{16.8} & \textbf{12.6} \\

\bottomrule
\end{tabular}
\end{table}

\begin{table}[t]
\centering
\scriptsize
\caption{
In-domain backbone robustness results.
For each dataset and backbone, the best result among the compared methods is highlighted in \textbf{bold}.
}
\label{tab:backbone_in_domain}
\setlength{\tabcolsep}{9.4pt}
\renewcommand{\arraystretch}{0.9}
\begin{tabular}{ll|cc|cc|cc}
\toprule
\multirow{2}{*}{\textbf{In-Domain Dataset}} 
& \multirow{2}{*}{\textbf{Backbone}}
& \multicolumn{2}{c|}{\textbf{Rec-SAVER}}
& \multicolumn{2}{c|}{\textbf{Rec-R1}}
& \multicolumn{2}{c}{\textbf{CURE}} \\
\cline{3-8}
& & \textbf{HR@5} & \textbf{NDCG@5}
  & \textbf{HR@5} & \textbf{NDCG@5}
  & \textbf{HR@5} & \textbf{NDCG@5} \\
\midrule

Fashion & Qwen
& 31.4 & 23.0
& 33.8 & 24.5
& \textbf{39.5} & \textbf{26.3} \\

Fashion & Gemma
& 39.6 & 26.9
& 34.9 & 22.7
& \textbf{43.1} & \textbf{30.9} \\

Grocery & Qwen
& \textbf{23.1} & \textbf{16.5}
& 23.0 & \textbf{16.5}
& \textbf{23.1} & 16.3 \\

Grocery & Gemma
& \textbf{27.9} & \textbf{19.5}
& 25.9 & 18.6
& 24.5 & 18.3 \\

Clothing & Qwen
& 19.5 & 13.7
& 19.8 & 14.4
& \textbf{26.4} & \textbf{18.1} \\

Clothing & Gemma
& 26.8 & 17.7
& \textbf{32.5} & 20.7
& 31.0 & \textbf{20.8} \\

Health & Qwen
& 18.4 & 12.3
& 18.5 & 13.3
& \textbf{23.5} & \textbf{14.1} \\

Health & Gemma
& 18.3 & 11.5
& 9.7 & 6.5
& \textbf{20.9} & \textbf{14.2} \\

CDs & Qwen
& 34.1 & 25.0
& 35.1 & \textbf{27.0}
& \textbf{39.3} & 24.2 \\

CDs & Gemma
& 35.2 & 23.2
& 32.6 & 21.0
& \textbf{36.8} & \textbf{27.7} \\

MovieLens & Qwen
& 15.4 & 9.8
& 13.3 & 8.0
& \textbf{15.7} & \textbf{9.8} \\

MovieLens & Gemma
& 11.9 & 7.1
& 9.7 & 5.8
& \textbf{13.4} & \textbf{8.2} \\

\bottomrule
\end{tabular}
\end{table}

\subsection{Robustness under Sparse-Transfer and Cold-Start-like Scenarios}
\label{app:sparse_transfer}


\begin{wraptable}[4]{r}{5.6cm}
\small
\setlength{\tabcolsep}{1.8pt}
\vspace{-1.6em}
\caption{
Dataset Statistics
}
\centering
\resizebox{5.6cm}{!}{
\setlength{\tabcolsep}{1.3pt}
\renewcommand{\arraystretch}{1.1}
\begin{tabular}{c|c|cc}
\toprule
\textbf{Dataset} &
  \textbf{Domain} &
  \textbf{\#Users} &
  \textbf{\#Items} \\ \hline

\multirow{2}{*}{\textbf{Amazon Review}}
& \textbf{All Beauty}          & 8,367  & 3,049 \\
& \textbf{Musical Instruments} & 10,846 & 4,213 \\

\bottomrule
\end{tabular}
}
\label{tab:data_stat_simple}
\end{wraptable}

We clarify that CURE's stability mainly comes from reward normalization over multiple rollouts per input instance, rather than from relying on many historical interactions per user.
Thus, although pure cold-start recommendation is outside our primary scope, the method is less sensitive to limited user history than approaches that depend heavily on dense user profiles.
To further evaluate this point, we conduct additional sparse-transfer stress tests under a strictly user-disjoint setting.
Specifically, we evaluate zero-shot transfer on unseen target domains summarized in Table~\ref{tab:data_stat_simple}: \textit{All Beauty}, using models trained on Fashion/Clothing domains, and \textit{Musical Instruments}, using models trained on CDs/MovieLens domains.
As shown in Table~\ref{tab:sparse_transfer}, CURE improves over strong LLM-based recommenders in nearly all cases, demonstrating robust transferability even without user overlap.

\vspace{-0.3cm}
\begin{table}[h!]
\centering
\scriptsize
\caption{
Sparse-transfer stress test on unseen target domains under a strictly user-disjoint setting.
The best and second-best results are highlighted in \textbf{bold} and \underline{underline}, respectively.
}
\label{tab:sparse_transfer}
\setlength{\tabcolsep}{6.1pt}
\renewcommand{\arraystretch}{0.9}
\begin{tabular}{l|ccc|ccc|ccc}
\toprule
\multirow{2}{*}{\textbf{Dataset}}
& \multicolumn{3}{c|}{\textbf{Rec-SAVER}}
& \multicolumn{3}{c|}{\textbf{Rec-R1}}
& \multicolumn{3}{c}{\textbf{CURE}} \\
\cline{2-10}
& \textbf{HR@1} & \textbf{HR@5} & \textbf{NDCG@5}
& \textbf{HR@1} & \textbf{HR@5} & \textbf{NDCG@5}
& \textbf{HR@1} & \textbf{HR@5} & \textbf{NDCG@5} \\
\midrule

\textit{All Beauty}
& 17.30 & 40.98 & 30.35
& \underline{18.94} & \underline{46.99} & \underline{33.65}
& \textbf{25.87} & \textbf{51.18} & \textbf{39.30} \\

\textit{Musical Instruments}
& 4.83 & \underline{15.17} & \underline{10.33}
& \textbf{5.89} & 13.59 & \underline{10.33}
& \underline{5.70} & \textbf{16.42} & \textbf{11.39} \\

\bottomrule
\end{tabular}
\end{table}
\vspace{-0.3cm}
\section{Conclusion}
\vspace{-0.3cm}
We address cross-domain recommendation in the non-overlapping user setting by generating cross-domain pseudo supervision and training an LLM recommender via coupled user-grouped RL. 
The resulting in- and cross-domain coupling delivers consistent gains on Amazon and MovieLens, with a significant CTR lift in an online A/B test.

\begin{ack}
We would like to thank SK Telecom for providing the GPU cluster and associated research infrastructure that enabled this work.

This work was supported by the Institute of Information \& Communications Technology Planning \& Evaluation (IITP) grant funded by the Korea government (MSIT) (RS-2019-II190075, Artificial Intelligence Graduate School Program (KAIST)), and the National Research Foundation of Korea (NRF) grant funded by the Korea government (MSIT) (RS-2025-00555621).
\end{ack}

\clearpage
\bibliographystyle{unsrtnat}
\bibliography{neurips_2026}
\clearpage
\appendix
\section*{Appendix}

In this appendix, we provide additional implementation details, experimental analyses, and theoretical proofs to support our results.
We first describe the datasets and evaluation settings (\Cref{sec:dataset_overall}), followed by implementation details and baseline methods (\Cref{sec:implementation_details,sec:llm_baseline_details}).
We then present extended ablation studies and rationale quality evaluations (\Cref{app:asp_submodule_ablation,app:rationale_quality}), along with a Jacobian derivation (\Cref{app:deriv_jacobian}).
Next, we detail the supervised fine-tuning procedure and the Agentic Synthetic Data Generation Pipeline (ASP), including its implementation, computational costs, and human evaluation (\Cref{sec:sft,sec: human_eval_protocol}).
Finally, we report the online A/B test results, computational complexity, and proofs supporting our theoretical analysis (\Cref{sec:ab_test_detail,sec:time_complexity,sec:proof_anchoring}).
Below is the table of contents for the appendix.

\startcontents[appendices]
\printcontents[appendices]{l}{1}{\setcounter{tocdepth}{2}}

\section{Dataset} \label{sec:dataset_overall}

\paragraph{Training Dataset.}
We conduct experiments on five \textbf{Amazon Review 2023}\footnote{{\color[HTML]{0037D7}\url{https://amazon-reviews-2023.github.io}}}~\citep{hou2024bridging} domains and the \textbf{MovieLens} dataset\footnote{{\color[HTML]{0037D7}\url{https://grouplens.org/datasets/movielens}}}~\citep{harper2015movielens}, which represent heterogeneous domains spanning e-commerce reviews and movie viewing behavior, as shown in Table~\ref{tab:data_stat}.
The Amazon Review dataset consists of domains with practical relevance to real-world applications, including (1) \textit{Amazon \textbf{Fashion}}, (2) \textit{\textbf{Clothing} Shoes and Jewelry}, (3) \textit{\textbf{Grocery} and Gourmet Food}, (4) \textit{\textbf{Health} and Household}, and (5) \textit{\textbf{CDs} and Vinyl}.
MovieLens 32M (\textbf{\textit{ml-32m}}) is a standard large-scale movie recommendation benchmark.
\textbf{We assume that these domains are operated as distinct platforms in practice}; for instance, \textit{Fashion} can be viewed as an online apparel shopping service, whereas \textit{Grocery} corresponds to an online grocery marketplace. 
\textbf{In the authors’ company, for example, both a mobile device sales platform and an e-commerce platform coexist, yet leveraging customer information across such services typically requires explicit user consent at the time of sign-up, which is often difficult to obtain in practice.}

During Agentic Synthetic Data Generation Pipeline (ASP)-based data generation, we construct semantically related domain pairs (source $\leftrightarrow$ target)—such as \setlength{\fboxsep}{0pt}\colorbox[HTML]{DAE8FC}{Fashion $\leftrightarrow$ Clothing}, \setlength{\fboxsep}{0pt}\colorbox[HTML]{DAE8FC}{Grocery $\leftrightarrow$ Health}, and \setlength{\fboxsep}{0pt}\colorbox[HTML]{DAE8FC}{CDs $\leftrightarrow$ ml-32m}—and also consider their reversed directions.
Overall, as shown in Table~\ref{tab:data_stat}, this results in six in-domain settings and six cross-domain settings (twelve in total), whose samples are jointly aggregated and used to sequentially train the model via SFT followed by CURE.

Specifically, SFT is performed using only in-domain samples, whereas CURE jointly optimizes both in-domain and cross-domain samples.
As a result, for each user, the training data used in CURE necessarily contains paired in-domain and cross-domain samples constructed from the same user history, enabling explicit user-level coupling during optimization.
Consequently, the in-domain and cross-domain settings share identical user-history statistics (as reported in Table~\ref{tab:data_stat}), differing only in the domain from which the next item to be predicted is drawn.

\begin{table}[h] \small 
\centering
\caption{Statistics of Training Dataset from ASP. User and item statistics are computed from source-domain user histories and are therefore \textbf{identical} for in- and cross-domain cases; the two settings differ only in the target labels (ground-truth vs. pseudo-labels).
}
\setlength{\tabcolsep}{3.9pt}
\renewcommand{\arraystretch}{1.1}
\label{tab:data_stat}
\begin{tabular}{c|c|ccccc}
\toprule
\textbf{Dataset} &
  \textbf{Domain} &
  \textbf{\#Users} &
  \textbf{\#Items} &
  \textbf{\begin{tabular}[c]{@{}c@{}}Avg \\ Length\end{tabular}} &
  \textbf{\begin{tabular}[c]{@{}c@{}}Avg Item \\ Purchase\end{tabular}} &
  \textbf{Sparsity} \\ \hline
\multirow{5}{*}{\textbf{\begin{tabular}[c]{@{}c@{}}In-Domain Case \\ (Ground-Truth Label) \end{tabular}}} &
  \textbf{Fashion $\rightarrow$ Fashion} &
  11,028 &
  59,004 &
  6.54 &
  1.23 &
  0.9994 \\
                   & \textbf{Clothing $\rightarrow$  Clothing}  & 13,766 & 107,353 & 11.83 & 1.65  & 0.9994 \\
                   & \textbf{Grocery $\rightarrow$ Grocery}      
                   & 11,334 & 6,149   & 10.76 & 21.02 & 0.9926 \\
                   & \textbf{Health $\rightarrow$ Health} & 21,152 & 74,784  & 8.49  & 2.50  & 0.9994 \\ 
                   & \textbf{CDs $\rightarrow$ CDs}   & 17,035 & 83,774   & 13.71  & 1.97 & 0.9993 \\ 
                   & \textbf{ml-32m $\rightarrow$ ml-32m}   & 10,623 & 12,259  & 48.96  & 42.43  & 0.9960 \\ 
                   
                   \hline
\multirow{5}{*}{\textbf{\begin{tabular}[c]{@{}c@{}}Cross-Domain Case \\ (ASP-Generated Pseudo Label)\end{tabular}}} &
  \textbf{Fashion $\rightarrow$ Clothing} &
  11,028 &
  59,004 &
  6.54 &
  1.23 &
  0.9994 \\
                   & \textbf{Clothing $\rightarrow$  Fashion}  & 13,766 & 107,353 & 11.83 & 1.65  & 0.9994 \\
                   & \textbf{Grocery $\rightarrow$ Health}      
                   & 11,334 & 6,149   & 10.76 & 21.02 & 0.9926 \\
                   & \textbf{Health $\rightarrow$ Grocery} & 21,152 & 74,784  & 8.49  & 2.50  & 0.9994 \\ 
                   & \textbf{CDs $\rightarrow$ ml-32m}   & 17,035 & 83,774   & 13.71  & 1.97 & 0.9993 \\ 
                   & \textbf{ml-32m $\rightarrow$ CDs}   & 10,623 & 12,259  & 48.96  & 42.43  & 0.9960 \\ 
\bottomrule
\end{tabular}
\end{table}

\paragraph{Cost of Agentic Synthetic Data Generation Pipeline (ASP).}
Our ASP pipeline incurs non-trivial costs from LLM API usage and GPU computation.
It comprises three LLM modules---a \emph{Generation}, a \emph{Scorer}, and a \emph{Meta-Judge}---and we intentionally instantiate them with different backbones (\texttt{GPT-4.1} for generation, \texttt{Gemma-3-27B-it} for scoring, and \texttt{GPT-4.1-mini} for meta-judging), forming a diversified reasoning ensemble.
At an average LLM API cost of \$0.022975 per sample, generating approximately 150K training samples incurred about \$3.4K in total, which is manageable given that ASP is used only for one-time offline data construction.
While ASP can be relatively expensive when relying on commercial LLM APIs, the resulting training data enables substantial performance gains over prior methods; in production deployments, such improvements can translate to revenue uplift that typically outweighs the one-time data generation cost.
\textbf{Despite these costs, we publicly release the entire ASP-generated dataset to support and accelerate future research in non-overlapping cross-domain recommendation.}
It consists of three splits: an SFT training set, a CURE training set, and a held-out test set for evaluation.

\begin{findingbox}
\textbf{Dataset Link}: {\footnotesize\color[HTML]{0037D7}\url{https://drive.google.com/drive/folders/1uRyKuDbfqsOvr31d1UzJUoLm2SThp3eA?usp=drive_link}}
\end{findingbox}

\paragraph{Cross-Domain Evaluation Dataset.}
To evaluate cross-domain recommendation performance under a strictly source-to-target transfer setting, we construct a dedicated evaluation dataset from users whose historical interactions appear only in the source domain, while their final interaction belongs to the target domain.
For each such user, we use the source-domain interaction history as the input and the final target-domain item as the ground-truth label.
This design allows us to evaluate whether a model can recommend a target-domain item without observing any target-domain history in the input sequence.

\begin{wraptable}[8]{r}{9.0cm}
\small 
\setlength{\tabcolsep}{1.8pt}
\vspace{-1.6em}
\caption{
Statistics of Evaluation Datasets in Cross-Domain Scenarios (Source $\rightarrow$ Target)
}
\centering
    \resizebox{9.0cm}{!}{
    \setlength{\tabcolsep}{1.3pt}
    \renewcommand{\arraystretch}{1.1}
\setlength{\tabcolsep}{1.1pt}
\renewcommand{\arraystretch}{1.1}
\begin{tabular}{c|c|ccccc}
\toprule
\textbf{Dataset} &
  \textbf{Domain} &
  \textbf{\#Users} &
  \textbf{\#Items} &
  \textbf{\begin{tabular}[c]{@{}c@{}}Avg \\ Length\end{tabular}} &
  \textbf{\begin{tabular}[c]{@{}c@{}}Avg Item \\ Purchase\end{tabular}} &
  \textbf{Sparsity} \\ \hline
\multirow{5}{*}{\textbf{\begin{tabular}[c]{@{}c@{}}Amazon\\ Review\end{tabular}}} &
  \textbf{Fashion $\rightarrow$ Clothing} &
  1,546 &
  12,459 &
  8.56 &
  6.67 &
  0.9957 \\
                   & \textbf{Clothing $\rightarrow$ Fashion}  & 1,728 & 11,278   & 6.95 & 6.63 & 0.9962 \\
                   & \textbf{Grocery $\rightarrow$ Health}      & 1,590 & 9,854   & 7.23  & 6.75 & 0.9957 \\
                   & \textbf{Health $\rightarrow$ Grocery} & 1,948 & 11,860 & 7.13 & 6.78  & 0.9965 \\ 
\bottomrule
\end{tabular}
}
\label{sec:cross_domain_overlap_subset}
\end{wraptable}

This setting reflects a practical non-overlapping transfer scenario: from the model's perspective, the user provides only source-domain behavioral evidence, and the target-domain item is observed solely as the evaluation label.
In our Amazon Reviews data, such cross-domain transition cases are sparse, consistent with the observation that most users do not actively engage across multiple service domains (Fig.~\ref{fig:non_overlapping_intro}).
The constructed evaluation set is used exclusively for performance assessment and is not included in training.
We exclude MovieLens from this evaluation because it comes from a separate data source with no shared user trajectory with Amazon, making source-to-target ground-truth construction infeasible.
In addition, our online A/B test in Section~\ref{sec:ab_test_detail} further evaluates the deployed model in real service environments, where users are naturally non-overlapping across multiple domains and performance is measured from actual user feedback.
This provides a more practical validation of CURE under real non-overlapping scenarios beyond the limited offline overlapping-user evaluation.

\section{Reproducibility and Implementation Details} \label{sec:implementation_details}

All experiments were conducted on a cluster of four NVIDIA H100 GPUs.
To ensure reproducibility, we make our implementation code publicly available through anonymous links.

\begin{findingbox}
\textbf{Code Link}: {\footnotesize\color[HTML]{0037D7}\url{https://github.com/cpark88/CURE}}
\end{findingbox}

\begin{wraptable}[19]{r}{9.4cm}
\small 
\setlength{\tabcolsep}{1.8pt}
\vspace{-1.8em}
\caption{
Training hyperparameters for our model
}

\centering
    \resizebox{9.4cm}{!}{
    \setlength{\tabcolsep}{1.3pt}
    \renewcommand{\arraystretch}{1.1}
\begin{tabular}{ll}
\toprule
\textbf{Hyperparameter} & \textbf{Value} \\
\midrule
Batch size & 4 \\
Epochs & 2 \\
Optimizer & Paged AdamW (8-bit) \\
Learning rate & $5.0 \times 10^{-5}$ (cosine schedule, min LR applied) \\
Warm-up ratio & 0.05 \\
Gradient accumulation steps & 8 \\
Max sequence length & 12,000 \\
Weight decay & 0.01 (default) \\
Gradient clipping & 1.0 (default) \\
LoRA rank ($r$) & 8 \\
LoRA $\alpha$ & 16 \\
LoRA dropout & 0 \\
LoRA target modules & $v$-, $q$-, $o$-, gate-, up-, down-projections \\
Precision & bf16 \\
Gradient checkpointing & True \\
Parallelism & DeepSpeed ZeRO-2 \\
Hardware & 4 $\times$ NVIDIA H100 80GB GPUs \\
\bottomrule
\end{tabular}

}
\label{tab:hyperparams}
\end{wraptable}

\setlength{\tabcolsep}{3pt}

\paragraph{Hyperparameters}
Table~\ref{tab:hyperparams} summarizes the hyperparameter configurations used throughout our experiments, including the learning rate, batch size, optimizer, warm-up ratio, gradient clipping threshold, weight decay, and training epochs.
We adopt \texttt{Gemma-3-4B-it}~\citep{team2025gemma} as the LLM backbone for all models.
Training begins with supervised fine-tuning (SFT), where the model is optimized using only the in-domain samples.
In contrast, CURE jointly leverages the in-domain samples item together with cross-domain samples during training.
For CURE, we train the model for 2 epochs with a batch size of 4, employing the 8-bit paged AdamW optimizer and a cosine learning rate schedule with an initial learning rate of $5.0\times10^{-5}$ that decays to a predefined minimum.
We apply gradient accumulation with a factor of 8, set the warm-up ratio to 0.05, and allow a maximum input length of 12k tokens.
Training is conducted using DeepSpeed ZeRO-2 with bf16 mixed precision and gradient checkpointing enabled.
Parameter-efficient fine-tuning is performed via LoRA~\citep{hu2022lora}, with rank $r=8$, scaling factor $\alpha=16$, and zero dropout, applied to the $q$-, $v$-, $o$-, $gate$-, $up$-, and $down$-projection layers.
The number of output generations per sample in GRPO is set to 16.
Accordingly, within a single mini-batch, we obtain 32 outputs per user, corresponding to in-domain and cross-domain samples.
We then compute the mean and standard deviation of the rewards across these 32 outputs.
For SFT, we largely follow the same hyperparameter settings as CURE (Table~\ref{tab:hyperparams}), except that the batch size is increased to 12.
This SFT model serves as the initial checkpoint for all RL-based methods, including CURE and RL-based baselines such as Rec-R1.
All baselines and our model use identical user contexts and candidate sets within each prompt.

\paragraph{Evaluation Protocol}
We adopt a standard leave-one-out evaluation strategy, where the final interaction in each user sequence is reserved for testing, the penultimate interaction for validation, and all earlier interactions for training.
During evaluation, each inference prompt explicitly includes a candidate set consisting of the ground-truth target item and randomly sampled unseen negative items.
Unless otherwise specified, we use 200 candidate items per request, consisting of the ground-truth item and unseen negative candidates.
We include popularity-based unseen items as hard negatives (50\%) to complement random sampling and better reflect realistic candidate competition.
All baselines use the same candidate set construction.
DPO-based baselines require explicit construction of negative samples and were therefore trained with additional negatives.
GRPO-based baselines (e.g., Rec-R1) instead leverage all samples generated by ASP, consistent with the training setup used in our model.

\section{Baselines and Prior Methods}
\label{sec:llm_baseline_details}
\vspace{-0.15cm}

Collaborative filtering recommenders (CF-Rec) model user preferences based on co-occurrence patterns between users and items, leveraging historical interaction signals such as clicks, purchases, or ratings.
In this paradigm, each item is typically treated as a discrete identifier, and the model learns latent representations by capturing interaction statistics at the ID level, without explicitly utilizing item semantics or content information.
As a result, CF-Rec performs well when sufficient user–item interaction data are available within a domain.
However, in non-overlapping settings where users or items do not share interactions across domains, such co-occurrence signals are absent, rendering CF-Rec inapplicable to scenarios like ours.
\textbf{Accordingly, we include CF-Rec baselines for in-domain recommendation (Table~\ref{tab:result_1}), where collaborative signals are available, but exclude them from cross-domain evaluation (Table~\ref{tab:cross_result}) due to the absence of shared interactions.}

For CF-Rec, we implemented all methods within the RecBole framework~\citep{recbole[2.0]}\footnote{{\color[HTML]{0037D7}\url{https://github.com/RUCAIBox/RecBole}}}. 
We summarize the LLM-based baselines used in our experiments and describe their implementations below.

\noindent$\blacksquare$ \textbf{Rec-SAVER}~\citep{tsai2024leveraging} fine-tunes LLMs with paired recommended items and rationales, showing that rationale-supervised instruction tuning can improve recommendation quality in both zero-shot (i.e., non-overlapping cross-domain scenario) and fine-tuning regimes. 
We implemented this baseline from scratch.

\noindent$\blacksquare$ \textbf{S-DPO}~\citep{chen2024softmax} proposes a ranking-centric objective for LLM recommendation by reformulating Direct Preference Optimization (DPO) with a softmax over multiple negative samples. 
This design better separates preferred items from negatives and emphasizes hard negatives during optimization. 
We implemented this baseline entirely from scratch.

\noindent$\blacksquare$ \textbf{Intuitor}~\citep{zhao2025learning} is a GRPO-style reinforcement learning approach that uses the model’s own prediction confidence (self-certainty) as an intrinsic training signal, thereby avoiding reliance on external reward models or additional labels. 
We implemented Intuitor following the official repository\footnote{{\color[HTML]{0037D7}\url{https://github.com/sunblaze-ucb/Intuitor}}}.

\noindent$\blacksquare$ \textbf{TWiCERec} combines rationale-aware instruction tuning with collaborative filtering guidance, injecting CF-derived interaction patterns to address the limited collaborative exposure of LLM-based recommenders. 
Concretely, it uses confidence-weighted reinforcement learning where rewards depend on both next-item correctness and CF-model confidence, improving recommendation performance and rationale quality. 
This model is also trained in an LLM-based manner and showed competitive performance in our zero-shot cross-domain recommendation setting under the non-overlapping scenario.
Our implementation follows the authors’ official repository\footnote{{\color[HTML]{0037D7}\url{https://github.com/cpark88/TWiCE-Rec}}}.

\noindent$\blacksquare$ \textbf{Rec-R1}~\citep{lin2025rec} applies GRPO to recommendation, where the reward is based on whether the generated item matches the ground-truth next item. 
We built this baseline using a public GRPO implementation\footnote{{\color[HTML]{0037D7}\url{https://github.com/huggingface/open-r1}}}.

\noindent$\blacksquare$ \textbf{C-APO}\footnote{This work has not yet been formally published but is publicly available on OpenReview (link: \color[HTML]{0037D7}\url{https://openreview.net/forum?id=WYfDoB44xy}).} introduces Coherent Preference (CP) as a complementary signal to Revealed Preference (RP), motivated by the observation that observed behaviors can be noisy and may not always reflect consistent intent. 
Its conflict-aware DPO formulation jointly optimizes RP- and CP-derived orderings and dynamically balances them when the two signals agree or disagree, yielding robust recommendations and more logically consistent rationales. 
We implemented this baseline with reference to the official repository\footnote{{\color[HTML]{0037D7}\url{https://github.com/cpark88/C-APO}}}.

\noindent$\blacksquare$ \textbf{$\text{SumRec}_{\text{DPO}}$}~\citep{tajiri2025refining} trains with DPO using LLM-generated dialogue summaries paired with recommendation supervision, originally designed for multi-turn conversational recommendation. 
To fit our single-turn sequential setting, we adapt the training pipeline by applying SFT and DPO on single-turn inputs constructed from user histories. 
We implemented this baseline from scratch.

\noindent$\blacksquare$ \textbf{VUG}~\citep{chen2025leave} addresses fairness-aware cross-domain recommendation by mitigating the performance gap between overlapping and non-overlapping users. 
It generates virtual source-domain user representations for non-overlapping target-domain users using dual attention over user-user and item-item similarities, together with a limiter that aligns generated users with the source-domain distribution while preserving user-specific characteristics. 
Since VUG is originally designed as a model-agnostic CDR framework rather than an LLM-based recommender, we adapt it as a non-overlapping CDR baseline under our evaluation protocol. 
We implemented this baseline following the original paper.

\noindent$\blacksquare$ \textbf{ALCDR}~\citep{zhao2023beyond} formulates cross-domain recommendation as adaptive anchor-link learning, arguing that directly transferring knowledge through overlapping users may be noisy when user preferences differ across domains. 
It learns task-relevant cross-domain anchor links via optimal transport and then aggregates intra-domain and inter-domain collaborative signals with graph-based and attention-based modules. 
Since ALCDR is originally designed for conventional CDR rather than LLM-based recommendation, we adapt it as a non-overlapping CDR baseline under our evaluation protocol. 
We reproduce this baseline using the training procedure described in the original work.

\noindent$\blacksquare$ \textbf{TCPLP}~\citep{guo2025semantic} addresses many-to-one non-overlapping cross-domain sequential recommendation by representing items with textual descriptions rather than atomic IDs. 
It leverages natural language semantics as a bridge across disjoint domains and learns transferable knowledge through domain-shared and domain-specific prompts encoded by a co-attention network. 
The model is trained with a two-stage pre-training and prompt-tuning strategy to first capture multi-domain prior knowledge and then adapt it to the target domain. 
Since TCPLP is originally designed for non-overlapping cross-domain sequential recommendation, we adapt it as a strong semantic-enhanced CDR baseline under our evaluation protocol. 
We implemented this baseline following the paper's methodology.

\section{Extended Ablation Study on ASP Submodules}
\label{app:asp_submodule_ablation}

To further analyze the contribution of each component in the Agentic Synthetic Data Generation Pipeline (ASP), we conduct an additional ablation study focused on the \emph{Meta-Judge} module.
Specifically, we compare the full ASP pipeline with a variant that removes the Meta-Judge while keeping the remaining pseudo-label construction process unchanged.
After constructing pseudo-labels under each setting, we train the same downstream CURE policy model and evaluate its recommendation performance.

As shown in Table~\ref{tab:asp_meta_judge_ablation}, removing the Meta-Judge consistently degrades performance in both cross-domain and in-domain recommendation tasks.
This suggests that the Meta-Judge plays an important role in filtering noisy pseudo-labels and improving the reliability of ASP-generated supervision.

\begin{table}[t]
\centering
\scriptsize
\caption{
Extended ablation study on the Meta-Judge module in ASP.
We compare downstream CURE performance when pseudo-labels are constructed with and without the Meta-Judge.
}
\label{tab:asp_meta_judge_ablation}
\setlength{\tabcolsep}{23.0pt}
\renewcommand{\arraystretch}{1.12}

\begin{tabular}{l|cc|cc}
\toprule
\multicolumn{5}{c}{\textbf{Cross-Domain Evaluation}} \\
\midrule
\multirow{2}{*}{\textbf{ASP Variant}}
& \multicolumn{2}{c|}{\textbf{Fashion $\rightarrow$ Clothing}}
& \multicolumn{2}{c}{\textbf{Grocery $\rightarrow$ Health}} \\
\cline{2-5}
& \textbf{HR@1} & \textbf{NDCG@5}
& \textbf{HR@1} & \textbf{NDCG@5} \\
\midrule
No Meta-Judge
& 6.7 & 13.2
& 2.5 & 6.9 \\
Including Meta-Judge
& \textbf{9.8} & \textbf{16.6}
& \textbf{4.1} & \textbf{8.9} \\
\midrule
\multicolumn{5}{c}{\textbf{In-Domain Evaluation}} \\
\midrule
\multirow{2}{*}{\textbf{ASP Variant}}
& \multicolumn{2}{c|}{\textbf{Amazon Fashion}}
& \multicolumn{2}{c}{\textbf{Health}} \\
\cline{2-5}
& \textbf{HR@1} & \textbf{NDCG@5}
& \textbf{HR@1} & \textbf{NDCG@5} \\
\midrule
No Meta-Judge
& 9.8 & 19.6
& 2.9 & 6.5 \\
Including Meta-Judge
& \textbf{16.8} & \textbf{31.0}
& \textbf{6.9} & \textbf{14.2} \\
\bottomrule
\end{tabular}
\end{table}

\section{Rationale Quality Evaluation}
\label{app:rationale_quality}

A potential concern is that optimizing recommendation performance may lead to reward hacking, where the model produces plausible-looking but low-quality rationales.
To examine this, we conduct an additional rationale-quality evaluation on 600 samples from two domains, with 300 samples each from Grocery and Health.
We first verify item validity and then evaluate the generated rationales using an independent LLM  (i.e., \textsc{gpt-4o}) that is different from the rationale-generation model.

Each rationale is rated on a 4-point scale:
0 indicates an incorrect or hallucinated rationale, 1 indicates a correct but weak rationale, 2 indicates a correct and reasonable rationale, and 3 indicates a correct and persuasive rationale.
To validate the evaluator, we compare its judgments against 250 human-labeled samples and observe substantial agreement (QWK = 0.75, $p < 0.0001$).
As shown in Table~\ref{tab:rationale_quality}, CURE achieves the highest proportion of high-quality rationales, measured by the percentage of samples rated as 2 or 3, in both domains.

\begin{table}[t]
\centering
\scriptsize
\caption{
Rationale quality evaluation on Grocery and Health.
Scores denote the percentage of generated rationales assigned to each quality level.
Higher values are better for scores 2 and 3, while lower values are better for scores 0 and 1.
The final row reports the proportion of high-quality rationales, i.e., scores 2--3.
}
\label{tab:rationale_quality}
\setlength{\tabcolsep}{5.0pt}
\renewcommand{\arraystretch}{1.10}
\begin{tabular}{l|ccccc|ccccc}
\toprule
\multirow{2}{*}{\textbf{Score}}
& \multicolumn{5}{c|}{\textbf{Grocery}}
& \multicolumn{5}{c}{\textbf{Health}} \\
\cline{2-11}
& \textbf{SFT} & \textbf{Rec-R1} & \textbf{TWiCERec} & \textbf{Gemma-12B} & \textbf{CURE}
& \textbf{SFT} & \textbf{Rec-R1} & \textbf{TWiCERec} & \textbf{Gemma-12B} & \textbf{CURE} \\
\midrule
0 
& 5.67 & 5.00 & 5.00 & 4.67 & \textbf{4.33}
& \textbf{1.33} & 3.67 & 7.00 & 4.33 & 1.67 \\

1 
& 2.00 & 1.33 & 4.67 & 7.33 & \textbf{1.00}
& 4.00 & \textbf{2.00} & 7.33 & 5.33 & \textbf{2.00} \\

2 
& 6.67 & 4.00 & 7.00 & 20.00 & 5.33
& 10.00 & 4.67 & 11.33 & 15.67 & 5.33 \\

3 
& 85.67 & \textbf{89.67} & 83.33 & 68.00 & 89.33
& 84.67 & 89.67 & 74.33 & 74.67 & \textbf{91.00} \\
\midrule
\cellcolor[HTML]{EFEFEF}\textbf{Score 2--3}
& \cellcolor[HTML]{EFEFEF}92.34
& \cellcolor[HTML]{EFEFEF}93.67
& \cellcolor[HTML]{EFEFEF}90.33
& \cellcolor[HTML]{EFEFEF}88.00
& \cellcolor[HTML]{EFEFEF}\textbf{94.66}
& \cellcolor[HTML]{EFEFEF}94.67
& \cellcolor[HTML]{EFEFEF}94.34
& \cellcolor[HTML]{EFEFEF}85.66
& \cellcolor[HTML]{EFEFEF}90.34
& \cellcolor[HTML]{EFEFEF}\textbf{96.33} \\
\bottomrule
\end{tabular}
\end{table}

\section{Derivation of Jacobian of $A_j$ with respect to $\hat{\rho}_k$} \label{app:deriv_jacobian}

Consider a user group with $n:=|O|$ sampled outputs and calibrated rewards $\hat{\rho}=(\hat{\rho}_1,\dots,\hat{\rho}_n)$. 
Define the within-group mean and (population) standard deviation as $\mu = \frac{1}{n}\sum_{i=1}^n \hat{\rho}_i,\;\;  \sigma = \sqrt{\frac{1}{n}\sum_{i=1}^n (\hat{\rho}_i-\mu)^2}, $ and the standardized advantage (assuming $\epsilon=0$) as $A_j = \frac{\hat{\rho}_j-\mu}{\sigma}$.
We derive the Jacobian entry $\frac{\partial A_j}{\partial \hat{\rho}_k}$ for $n\ge 2$ and $\sigma>0$.

\paragraph{Step 1: Derivative of the mean.}
The partial derivative of the mean with respect to $\hat{\rho}_k$ is given by $\frac{\partial \mu}{\partial \hat{\rho}_k}= \frac{\partial}{\partial \hat{\rho}_k}\left(\frac{1}{n}\sum_{i=1}^n \hat{\rho}_i\right)= \frac{1}{n}.$

Let $u_j:=\hat{\rho}_j-\mu$. 
Then, we have $\frac{\partial u_j}{\partial \hat{\rho}_k}= \mathbb{I}[j=k] - \frac{1}{n}.$

\paragraph{Step 2: Derivative of the standard deviation.}
Let $v := \frac{1}{n}\sum_{i=1}^n (\hat{\rho}_i-\mu)^2, \; \sigma=\sqrt{v}.$
By the chain rule, $\frac{\partial \sigma}{\partial \hat{\rho}_k}
= \frac{1}{2\sigma}\frac{\partial v}{\partial \hat{\rho}_k}.$
Denoting $s_i:=\hat{\rho}_i-\mu$, we have $v=\frac{1}{n}\sum_i s_i^2$ and
\begin{align}
\frac{\partial v}{\partial \hat{\rho}_k}
&= \frac{1}{n}\sum_{i=1}^n 2s_i \frac{\partial s_i}{\partial \hat{\rho}_k}
= \frac{2}{n}\sum_{i=1}^n s_i\left(\mathbb{I}[i=k]-\frac{1}{n}\right) \\
&= \frac{2}{n}\left(s_k-\frac{1}{n}\sum_{i=1}^n s_i\right)
= \frac{2}{n}s_k
= \frac{2}{n}(\hat{\rho}_k-\mu),
\end{align}
where we used $\sum_i s_i=\sum_i(\hat{\rho}_i-\mu)=0$. Therefore,
\begin{equation}
\frac{\partial \sigma}{\partial \hat{\rho}_k}
= \frac{1}{2\sigma}\cdot \frac{2}{n}(\hat{\rho}_k-\mu)
= \frac{\hat{\rho}_k-\mu}{n\sigma}.
\end{equation}

\paragraph{Step 3: Jacobian entry.}
Since $A_j = u_j/\sigma$,
\begin{align}
\frac{\partial A_j}{\partial \hat{\rho}_k}
&= \frac{1}{\sigma}\frac{\partial u_j}{\partial \hat{\rho}_k}
- \frac{u_j}{\sigma^2}\frac{\partial \sigma}{\partial \hat{\rho}_k} \\
&= \frac{\mathbb{I}[j=k]-\frac{1}{n}}{\sigma}
- \frac{(\hat{\rho}_j-\mu)}{\sigma^2}\cdot \frac{\hat{\rho}_k-\mu}{n\sigma} \\
&= \frac{\mathbb{I}[j=k]-\frac{1}{n}}{\sigma}
- \frac{(\hat{\rho}_j-\mu)(\hat{\rho}_k-\mu)}{n\sigma^3},
\end{align}
which matches Eq.~\ref{eq:coupling_jacobian}.

\section{Supervised Fine-Tuning before CURE}
\label{sec:sft}

\paragraph{Training}
Supervised fine-tuning (SFT) is a common preliminary step for LLM-based recommender systems, serving to adapt general-purpose language models to recommendation-specific behaviors.
This procedure typically involves two stages: first, converting recommendation data into instruction-style prompt–output pairs, and second, fine-tuning the model on these pairs.
For each user $u$, we construct an input prompt $q^{\text{in}}_{u}$ that encodes the user’s interaction history $I^{d}_{u}$, a candidate item set $C^{d}_{u}$, and an explicit instruction describing the sequential recommendation task.
The corresponding output $y_{u}$ consists of the selected target item $i^{d}_{+}\in C^{d}_{u}$ along with its associated rationale $r^{d}_{+}$, yielding a supervised training pair $(q^{\text{in}}_{u}, y_{u})$.
Approximately $10\%$ of the SFT examples are later reused during the CURE stage to ensure continuity between the two training phases.

In the second stage, the LLM-based recommender $f_{\theta}$ is optimized on these prompt–output pairs using a causal language modeling objective~\citep{liao2024rosepo}.
This training objective encourages the model to generate the target output autoregressively, predicting each token conditioned on the input prompt and previously generated tokens.
Under this formulation, recommendation is framed as a sequence generation problem, where the model learns to produce both the recommended item and its rationale.
Formally, given training pairs $(q^{\text{in}}_{u}, y_{u})$, the optimization objective is defined as:

\vspace{-0.3cm}
\begin{equation}
\label{equation:sft_obj}
\begin{split}
&\text{max}_{\theta}\sum_{(q_{u}^{\text{in}}, y_{u})}\sum_{t=1}^{|y_{u}|}\text{log}(P_{\theta}(y_{u,t})|q^{\text{in}}_{u}, y_{u,<t}),
\end{split}
\end{equation}
where $|y_{u}|$ denotes the length of the output sequence, $y_{u,t}$ represents the $t$-th token, and $y_{u,<t}$ denotes all preceding tokens.

Despite its effectiveness, this SFT objective primarily conditions on observed target items and does not explicitly account for user preference alignment, which lies at the core of recommendation problems.

\noindent\textbf{Prompt Example}
The SFT prompt is constructed to guide the model toward identifying the most suitable item among a set of candidate recommendations based on the user’s purchase history, while simultaneously producing a natural-language rationale that justifies the selection.

\begin{tcolorbox}[title={An example prompt for Supervised Fine-Tuning}, center title, colback=white, boxrule=0.8pt, arc=5pt,
  top=0.02pt, bottom=0.02pt, left=0.02pt, right=0.02pt,  
  boxsep=0.5pt,  
  enhanced]
  \begin{tcolorbox}[colback=lightgray, colframe=black, boxrule=0.6pt,
    arc=3pt, boxsep=3pt,  
    left=1pt, right=1pt, top=1pt, bottom=1pt]  
  \scriptsize 
\setlength{\fboxsep}{0.8pt}\colorbox[HTML]{f4d03f}{\textbf{\#Prompt $q_{u}^{\text{in}}$}} \\
Based on \textbf{{[}Purchase History{]}}, use your logical reasoning process to identify the most suitable item for this customer from the \textbf{{[}Candidate List{]}}.
Then, include your reasoning inside the \textless{}\texttt{think}\textgreater \textless{}\texttt{/think}\textgreater tag and the recommended item inside the \textless{}\texttt{item}\textgreater \textless{}\texttt{/item}\textgreater tag.\\
\textbf{{[}Purchase History{]}} (1) Title: Bela fleck \& abigail washburn  (2) Title: Love me or leave me: from the sound track 1955 film,...(truncated)  \setlength{\fboxsep}{0.8pt}\colorbox[HTML]{9FE2BF}{$\leftarrow I^{d}_{u}$}\\
\textbf{{[}Candidate List{]}}: (omitted for brevity)\setlength{\fboxsep}{0.8pt}\colorbox[HTML]{9FE2BF}{$\leftarrow C^{d}_{u}$}\\
\\
\setlength{\fboxsep}{0.75pt}\colorbox[HTML]{f4d03f}{\textbf{\#Response $y_{u}$}} \\
\textless{}\texttt{think}\textgreater Given your appreciation for classic American music and musical storytelling-evident from your enjoyment Love Me or Leave Me (1955), ... (truncated) \textless{}\texttt{/think}\textgreater  \setlength{\fboxsep}{0.5pt}\colorbox[HTML]{9FE2BF}{$\leftarrow r^{d}_{+}$}\\
\textless{}\texttt{item}\textgreater Love Me or Leave Me \textless{}\texttt{/item}\textgreater  \setlength{\fboxsep}{0.75pt}\colorbox[HTML]{9FE2BF}{$\leftarrow i_{+}^{d}$} 
  \end{tcolorbox}
\end{tcolorbox}

\section{Implementation Details of Agentic Synthetic Data Generation Pipeline (ASP)} \label{sec: human_eval_protocol}

\subsection{System Prompts for Each LLM in ASP}
In ASP, the individual LLMs are interconnected using LangGraph and operate as coordinated agents.
Each LLM is equipped with a role-specific system prompt tailored to its designated function.
The code-level prompts for each LLM, constructed with LangGraph, are specified as follows.
\subsubsection{Generator LLM}
The Generation LLM generates a recommended item and an accompanying post-hoc rationale conditioned on a user’s historical interactions and cross-domain candidate items, ensuring logical consistency with the user’s history and adherence to a predefined output schema.

\begin{minted}[fontsize=\footnotesize, frame=single, breaklines]{python}
GEN_PROMPT = ChatPromptTemplate.from_messages([
    ("system",
     "You are a recommendation expert tasked with generating a rationale for the next item "
     "purchased by a customer, based on their prior user history among candidate items. "
     "Note that the user history and candidate items come from different domains, representing a cross-domain setting. "
     "Given user's history and candidate items, produce a target recommended item and a post-hoc rationale that is logically consistent "
     "with the history and explains why the target item is recommended in English. "
     "Keep it natural, specific, and within seven sentences. Return content matching the "
     "enforced schema."),
    ("user",
     "User history:\\n{historyList}\\n\\nCandidate items:\\n{candidates}")
])
\end{minted}

\subsubsection{Scoring LLM}
The Scoring LLM serves as a strict evaluator that assesses the logical coherence between a user’s interaction history and the generated recommendation rationale.
Given the user history, the target recommended item, and its rationale, it assigns a discrete coherence score on a 7-point scale, accompanied by a brief justification.
The evaluation protocol is intentionally conservative, encouraging high scores only when the rationale is strongly aligned with the user’s historical context, and penalizing weak or unpersuasive explanations to ensure reliable downstream supervision.

\begin{minted}[fontsize=\footnotesize, frame=single, breaklines]{python}
EVAL_PROMPT = ChatPromptTemplate.from_messages([
    ("system",
     "You are a recommendation expert and a strict evaluator. "
     "Score the logical coherence between the user history and the recommendation rationale on a scale of 1 - 7 (
     "1: Very Weak -- No connection, "
     "2: Weak -- Poorly justified, "
     "3: Slightly Weak -- Minimal relevance, "
     "4: Neutral -- Ambiguous or marginally related, "
     "5: Slightly Strong -- Generally aligned, "
     "6: Strong -- Well aligned and logical, "
     "7: Very Strong -- Highly coherent and contextually perfect). "
     "And explain the justification behind the coherence score (1--7) you assigned to the recommendation."
     "You should give scores of 6 or higher only with great caution. "
     "If the rationale lacks persuasiveness, you must assign a score of 3 or lower!!! "
     "Return only a value matching the enforced schema."),
    ("user",
     "User history:\\n{history_list}\\n\\nTarget item:\\n{target_item}\\n\\nRationale:\\n{rationale}")
])
\end{minted}

\subsubsection{Meta-Judge LLM}
The Meta-Judge LLM acts as a conservative human proxy that verifies the overall plausibility of the coherence evaluation produced by the Scoring LLM.
Given the user history, target item, generated rationale, coherence score, and its justification, it determines whether the assigned score—high or low—is appropriate and internally consistent.
The Meta-Judge LLM adopts a conservative rejection policy under uncertainty, ensuring that only reliable and well-grounded evaluations are retained for downstream use.

\begin{minted}[fontsize=\footnotesize, frame=single, breaklines]{python}
META_PROMPT = ChatPromptTemplate.from_messages([
    ("system",
     "You are a recommendation expert, acting as a human evaluator. "
     "Given a user history, target item, rationale, justification of coherence score, "
     "and coherence score (1--7) "
     "(1: Very Weak -- No connection, "
     "2: Weak -- Poorly justified, "
     "3: Slightly Weak -- Minimal relevance, "
     "4: Neutral -- Ambiguous or marginally related, "
     "5: Slightly Strong -- Generally aligned, "
     "6: Strong -- Well aligned and logical, "
     "7: Very Strong -- Highly coherent and contextually perfect), "
     "decide whether the rationale and score are plausible and valid overall. "
     "Be conservative: prefer False if unsure. "
     "If the score is 6 or higher, the rationale should be reasonably persuasive; "
     "if the score is low, the rationale should lack persuasiveness and show little to no relevance between the user history and the target item. "
     "You are judging whether the score itself - whether high or low  - is appropriate. "
     "Return only a value matching the enforced schema."),
    ("user",
     "User history:\\n{historyList}\\n\\nTarget item:\\n{target_item}"
     "\\n\\nRationale:\\n{rationale}"
     "\\n\\nScore:\\n{score}"
     "\\n\\nJustification of score:\\n{eval_reason}")
])
\end{minted}

\subsection{Implementation Details of ASP Tools} \label{subsec:asp_tool}
We design a retriever tool within ASP to construct cross-domain recommendation data by searching for candidate items in the target domain that are semantically aligned with a given user history.
This tool is activated specifically in the cross-domain setting, where the user’s interaction history originates from a source domain and recommendations are generated for a different target domain.
Concretely, we first encode the user history using a sentence embedding model such as SBERT~\citep{reimers2019sentencebertsentenceembeddingsusing}.
We then perform a semantic search over pre-chunked embeddings of all items in the target domain, retrieving the top-$N$ most semantically similar items from a large candidate pool (often consisting of tens of thousands of items).
This retrieval step follows a retrieval-augmented generation (RAG) paradigm and yields a target-domain candidate set.
Conditioned on the source-domain user history and the retrieved target-domain candidate set, the Generation LLM is prompted to select the most appropriate item from the candidates and to generate an accompanying recommendation rationale grounded in the user’s historical preferences.
In addition, we introduce a memory tool to support iterative refinement during generation.
If an output is assigned a score below a predefined threshold $S^{*}$ by the Scoring LLM, or is judged as False by the Meta-Judge LLM, the previously generated outputs are appended to the prompt via the memory tool.
This mechanism explicitly instructs the Generation LLM to produce a new output that is distinct from prior attempts, encouraging diversity and avoiding repeated failure modes.
The retry process is capped at a maximum of 10 iterations.
If a sample fails to pass the scoring and meta-judging criteria within this limit, it is discarded and excluded from the final training data.

\subsection{ASP Construction Cost and Deployment Efficiency}
\label{app:asp_efficiency}

We emphasize that ASP is used only as an \emph{offline data construction pipeline}, rather than as a serving-time recommender.
The actual online recommender is the resulting CURE policy model, which is substantially smaller and more efficient to serve.
Thus, the computational overhead of ASP is incurred only once during pseudo-label generation and does not affect deployment-time latency.

Table~\ref{tab:asp_cost_breakdown} reports the per-sample cost breakdown of ASP.
Although ASP uses a multi-LLM pipeline for generation, scoring, and meta-judging, the total cost remains confined to offline data construction.
The LLM API cost was about \$0.022975 per sample, resulting in a total cost of approximately \$3.4K for generating 150K samples.
We consider this cost reasonable, as the synthetic data is required only once for initial training; after deployment, the model can be updated using continuously collected user feedback logs.
In contrast, Table~\ref{tab:asp_deployment_efficiency} shows that CURE can be served with low latency and modest GPU memory when deployed with standard inference engines such as vLLM.

\begin{table}[t]
\centering
\footnotesize
\caption{
Per-sample cost breakdown of the ASP pseudo-label construction pipeline.
ASP is used only offline and is not part of online serving.
}
\label{tab:asp_cost_breakdown}
\setlength{\tabcolsep}{31pt}
\renewcommand{\arraystretch}{1.08}
\begin{tabular}{lccc}
\toprule
\textbf{Component} & \textbf{Model Type} & \textbf{Latency} & \textbf{API Cost} \\
\midrule
Generator  & GPT-4.1       & 5.5s  & \$0.0225 \\
Scoring    & Gemma-3-27B   & 7.0s  & -- (Local) \\
Meta-judge & GPT-4.1-mini  & 2.5s  & \$0.000475 \\
\midrule
\textbf{Total ASP} & \textbf{Multi-LLM} & \textbf{15.0s} & \textbf{\$0.022975} \\
\bottomrule
\end{tabular}
\end{table}

\begin{table}[t]
\centering
\footnotesize
\caption{
Deployment efficiency comparison between offline ASP construction and online CURE serving.
}
\label{tab:asp_deployment_efficiency}
\setlength{\tabcolsep}{35pt}
\renewcommand{\arraystretch}{1.08}
\begin{tabular}{lcc}
\toprule
\textbf{Metric} & \textbf{ASP (Offline)} & \textbf{CURE (Online Serving)} \\
\midrule
Inference Latency & 15.0s / sample & 0.14s / sample via vLLM \\
GPU Memory        & 21GB+          & 8GB \\
\bottomrule
\end{tabular}
\end{table}

\subsection{Human Evaluation Protocol}

To assess the alignment between the LLM-based meta-judge and human evaluators, we conduct a statistical agreement analysis on binary (True/False) judgments. 
For each sample, we collect annotations from eight human\footnote{A total of eight domain experts participated in the evaluation: one service marketer (male, age 34); three service engineers (male, ages 41, 33, and 29); and four data scientists (male, ages 37, 33, 31, and 30). This group reflects diverse professional roles spanning product, engineering, and modeling. } judges and define the human reference label via majority voting.
We asked eight domain experts to independently provide binary (True/False) judgments on 300 samples using the same criteria as the Meta-Judge LLM, and compared the resulting majority-vote labels against the Meta-Judge LLM outputs.
On this evaluation dataset, the Meta-Judge LLM achieved a simple agreement rate of 75.0\% (95\% Wilson confidence interval: [0.70, 0.80]), indicating a high level of consistency with human judgments. To account for agreement expected by chance, we further computed Cohen’s Kappa between the LLM predictions and the human reference labels. The resulting chance-corrected agreement was statistically significant ($\kappa = 0.4775$; bootstrap standard error = 0.1624; 95\% bootstrap confidence interval: [0.1190, 0.7441]), suggesting moderate agreement beyond chance.
To contextualize this result, we additionally measured inter-annotator reliability among the eight human experts using Fleiss’ $\kappa$. 
The obtained value of 0.51 reflects strong consistency across human judgments and serves as an empirical upper bound on the agreement achievable by an automated evaluator under the same criteria. Together, these results indicate that the Meta-Judge LLM operates close to the level of human consensus while maintaining statistically meaningful agreement beyond chance.
Overall, these results demonstrate that the LLM meta-judge exhibits human-aligned judgment behavior at a level approaching human–human agreement, despite inherent annotation noise.

\section{Online A/B Test Details} \label{sec:ab_test_detail}

We validated our approach in a real-world production deployment and ran an online A/B test as a pilot study during August--December 2025.
In the live setting, each user was shown a single (top-1) recommended item together with a short rationale explaining the suggestion.
We served a customized variant of our model that satisfies product and business constraints.
We compared against three baselines: (i) a popularity-based model, (ii) a conventional machine-learning (ML) recommender, and (iii) an LLM model trained with GRPO only, which generates both the recommendation and a rationale.
Traffic was assigned at the user level using a stable hash-based randomization into four buckets (Popularity, ML, GRPO, Ours).

Table~\ref{tab:online_ab} reports the main online A/B results.
Relative to the ML baseline, our method achieves a +55.7\% lift in CTR (14.07\% vs.\ 9.04\%), corresponding to an absolute gain of +5.03\%p. 
This improvement is strongly supported by a one-sided two-proportion $z$-test ($Z=42.23$, $p<0.001$), with a 95\% confidence interval of [4.79\%p, 5.27\%p] for the absolute CTR difference. 
We observe similarly significant gains over the popularity-based model (14.07\% vs.\ 9.37\%; +4.70\%p, $Z=41.92$, $p<0.001$, 95\% CI = [4.46\%p, 4.93\%p]). 
Importantly, these improvements are obtained while maintaining low inference latency, indicating that the approach is practical for production deployment.

To rule out the possibility that the uplift is driven solely by the novelty of displaying rationales, we additionally include an LLM baseline trained with GRPO only, which also presents rationales to users but does not apply our CURE training method. 
Since both systems expose rationales, this comparison isolates the incremental benefit of our proposed optimization. 
Even under this stricter control, our method yields a statistically significant CTR increase over GRPO (14.07\% vs.\ 12.88\%), i.e., +1.18\%p ($Z=3.20$, $p<0.001$), with a 95\% confidence interval of [0.48\%p, 1.88\%p] for the absolute difference.
Finally, we also measure conversion rate (CVR), defined as purchases per impression, and observe consistent improvements over all baselines.

The online experiment was conducted with randomized (user-sticky) bucket assignment and all variants were served concurrently under identical eligibility and placement conditions. 
While the traffic allocation was intentionally unbalanced for risk control, randomization ensures that CTR comparisons remain unbiased, with unequal sample sizes primarily affecting statistical power.

\section{Time Complexity}
\label{sec:time_complexity}

\noindent\textbf{Theoretical Analysis}
Let $C_{\texttt{LLM}}$ denote the computational cost of a single forward--backward pass of the backbone LLM, and let $B$ be the mini-batch size.
For each prompt, GRPO samples $K$ candidate outputs.
In our training setup, for each user we construct $N$ prompts that share the same anchor history (1 in-domain and $N-1$ cross-domain), resulting in a user-level output group of size $|O| = N\cdot K$.

The policy computes log-probabilities and rewards for all sampled outputs, yielding a per-batch complexity of
$
\mathcal{O}\big(B \cdot |O| \cdot C_{\texttt{LLM}}\big)
=
\mathcal{O}\big(B \cdot NK \cdot C_{\texttt{LLM}}\big),
$
which matches the standard GRPO complexity under the same sampling budget.
CURE does not introduce additional LLM forward or backward passes beyond those required for sampling.

User-level grouping, joint normalization, and advantage computation operate on scalar rewards and incur an $\mathcal{O}(B \cdot |O|)$ cost, which is negligible relative to the backbone LLM computation.
These components therefore do not affect the overall asymptotic complexity, resulting in the same computational complexity as vanilla GRPO.

\noindent\textbf{Empirical Analysis}
We measure wall-clock training time using four NVIDIA H100 GPUs under identical optimization settings.
Consistent with the theoretical analysis, CURE exhibits training throughput comparable to standard GRPO.
In practice, training time is dominated by backbone LLM inference, and the additional operations introduced by user-level coupling and reward calibration have negligible impact.

\section{Proofs for Section~\ref{sec:theo_anal} (Theoretical Analysis)}
\label{sec:proof_anchoring}

\subsection{Proof of Lemma~\ref{lem:mean_attenuation_main}}
\label{app:proof_mean_attenuation}

Let $n_{\mathrm{in}} := |O_u^{\mathrm{in}}|$, $n_{\mathrm{cr}} := |O_u^{\mathrm{cr}}|$, and $N := n_{\mathrm{in}} + n_{\mathrm{cr}}$.
Recall the noise model in Section~\ref{subsection:noise_model}: for cross-domain rewards,
\[
\rho_{u,j}^{\mathrm{cr}}
=
(\rho_{u,j}^{\mathrm{cr}})^\star
+
\varepsilon_j,
\qquad
j\in\{1,\dots,n_{\mathrm{cr}}\},
\]
where $\mathbb{E}[\varepsilon_j]=0$ and $\mathrm{Var}(\varepsilon_j)\leq\sigma_\varepsilon^2$.
In-domain rewards are treated as noise-free:
\[
\rho_{u,k}^{\mathrm{in}}
=
(\rho_{u,k}^{\mathrm{in}})^\star,
\qquad
k\in\{1,\dots,n_{\mathrm{in}}\}.
\]

\paragraph{Step 1: Express the mean shifts in terms of noise.}
By definition,
\[
\mu_{u}^{\mathrm{cr}}
:=
\frac{1}{n_{\mathrm{cr}}}
\sum_{j=1}^{n_{\mathrm{cr}}}
\rho_{u,j}^{\mathrm{cr}},
\qquad
(\mu_{u}^{\mathrm{cr}})^\star
:=
\frac{1}{n_{\mathrm{cr}}}
\sum_{j=1}^{n_{\mathrm{cr}}}
(\rho_{u,j}^{\mathrm{cr}})^\star.
\]
Substituting
$\rho_{u,j}^{\mathrm{cr}}=(\rho_{u,j}^{\mathrm{cr}})^\star+\varepsilon_j$
gives
\begin{equation}
b^{\mathrm{unc}}_u
:=
\mu_{u}^{\mathrm{cr}}-(\mu_{u}^{\mathrm{cr}})^\star
=
\frac{1}{n_{\mathrm{cr}}}
\sum_{j=1}^{n_{\mathrm{cr}}}
\varepsilon_j.
\label{eq:app_mean_shift_unc}
\end{equation}

Similarly, the user-grouped mean over in- and cross-domain rewards is
\[
\mu_{u}^{\mathrm{in+cr}}
:=
\frac{1}{N}
\left(
\sum_{k=1}^{n_{\mathrm{in}}}
\rho_{u,k}^{\mathrm{in}}
+
\sum_{j=1}^{n_{\mathrm{cr}}}
\rho_{u,j}^{\mathrm{cr}}
\right),
\]
and its oracle counterpart is
\[
(\mu_{u}^{\mathrm{in+cr}})^\star
:=
\frac{1}{N}
\left(
\sum_{k=1}^{n_{\mathrm{in}}}
(\rho_{u,k}^{\mathrm{in}})^\star
+
\sum_{j=1}^{n_{\mathrm{cr}}}
(\rho_{u,j}^{\mathrm{cr}})^\star
\right).
\]
Since in-domain rewards are noise-free, their contributions cancel in the difference. Therefore,
\begin{equation}
b^{\mathrm{cpl}}_u
:=
\mu_{u}^{\mathrm{in+cr}}-(\mu_{u}^{\mathrm{in+cr}})^\star
=
\frac{1}{N}
\sum_{j=1}^{n_{\mathrm{cr}}}
\varepsilon_j.
\label{eq:app_mean_shift_cpl}
\end{equation}

Let
\[
\alpha := \frac{n_{\mathrm{cr}}}{N}.
\]
From \eqref{eq:app_mean_shift_unc} and \eqref{eq:app_mean_shift_cpl}, we have the deterministic relation
\begin{equation}
b^{\mathrm{cpl}}_u
=
\frac{1}{N}
\sum_{j=1}^{n_{\mathrm{cr}}}
\varepsilon_j
=
\frac{n_{\mathrm{cr}}}{N}
\left(
\frac{1}{n_{\mathrm{cr}}}
\sum_{j=1}^{n_{\mathrm{cr}}}
\varepsilon_j
\right)
=
\alpha b^{\mathrm{unc}}_u.
\label{eq:app_b_cpl_alpha_b_unc}
\end{equation}

\paragraph{Step 2: Compare the variances.}
Using \eqref{eq:app_b_cpl_alpha_b_unc},
\[
\mathrm{Var}\!\left(b^{\mathrm{cpl}}_u\right)
=
\mathrm{Var}\!\left(\alpha b^{\mathrm{unc}}_u\right)
=
\alpha^2
\mathrm{Var}\!\left(b^{\mathrm{unc}}_u\right).
\]
Since $\alpha=n_{\mathrm{cr}}/N$, this gives
\[
\mathrm{Var}\!\left(b^{\mathrm{cpl}}_u\right)
=
\left(\frac{n_{\mathrm{cr}}}{N}\right)^2
\mathrm{Var}\!\left(b^{\mathrm{unc}}_u\right),
\]
which proves the claimed equality.

For completeness, under independence and $\mathrm{Var}(\varepsilon_j)\leq\sigma_\varepsilon^2$,
\[
\mathrm{Var}\!\left(b^{\mathrm{unc}}_u\right)
=
\mathrm{Var}\!\left(
\frac{1}{n_{\mathrm{cr}}}
\sum_{j=1}^{n_{\mathrm{cr}}}
\varepsilon_j
\right)
=
\frac{1}{n_{\mathrm{cr}}^2}
\sum_{j=1}^{n_{\mathrm{cr}}}
\mathrm{Var}(\varepsilon_j)
\leq
\frac{\sigma_\varepsilon^2}{n_{\mathrm{cr}}},
\]
and
\[
\mathrm{Var}\!\left(b^{\mathrm{cpl}}_u\right)
=
\mathrm{Var}\!\left(
\frac{1}{N}
\sum_{j=1}^{n_{\mathrm{cr}}}
\varepsilon_j
\right)
=
\frac{1}{N^2}
\sum_{j=1}^{n_{\mathrm{cr}}}
\mathrm{Var}(\varepsilon_j)
\leq
\frac{n_{\mathrm{cr}}}{N^2}
\sigma_\varepsilon^2.
\]
\hfill$\square$

\subsection{Proof of Lemma~\ref{lem:pooled_std_lower_bound}}
\label{app:proof_pooled_std_lower_bound}

Let $R_u^{\mathrm{cr}}$ denote the set of cross-domain rewards for user $u$, and let $R_u^{\mathrm{in+cr}}$ denote the union of in- and cross-domain rewards.
Let
\[
\mu_u^{\mathrm{cr}}
=
\frac{1}{n_{\mathrm{cr}}}
\sum_{x\in R_u^{\mathrm{cr}}}
x,
\qquad
\mu_u^{\mathrm{in+cr}}
=
\frac{1}{N}
\sum_{x\in R_u^{\mathrm{in+cr}}}
x.
\]
We use the population variance convention:
\[
(\sigma_u^{\mathrm{cr}})^2
=
\frac{1}{n_{\mathrm{cr}}}
\sum_{x\in R_u^{\mathrm{cr}}}
(x-\mu_u^{\mathrm{cr}})^2,
\qquad
(\sigma_u^{\mathrm{in+cr}})^2
=
\frac{1}{N}
\sum_{x\in R_u^{\mathrm{in+cr}}}
(x-\mu_u^{\mathrm{in+cr}})^2.
\]

By definition,
\[
N(\sigma_u^{\mathrm{in+cr}})^2
=
\sum_{x\in R_u^{\mathrm{in+cr}}}
(x-\mu_u^{\mathrm{in+cr}})^2.
\]
Keeping only the cross-domain terms gives
\[
N(\sigma_u^{\mathrm{in+cr}})^2
\geq
\sum_{x\in R_u^{\mathrm{cr}}}
(x-\mu_u^{\mathrm{in+cr}})^2.
\]
For any finite set, the sum of squared deviations is minimized at the empirical mean of that set. Therefore,
\[
\sum_{x\in R_u^{\mathrm{cr}}}
(x-\mu_u^{\mathrm{in+cr}})^2
\geq
\sum_{x\in R_u^{\mathrm{cr}}}
(x-\mu_u^{\mathrm{cr}})^2.
\]
Equivalently, this follows from the variance decomposition
\[
\sum_{x\in R_u^{\mathrm{cr}}}
(x-\mu_u^{\mathrm{in+cr}})^2
=
\sum_{x\in R_u^{\mathrm{cr}}}
(x-\mu_u^{\mathrm{cr}})^2
+
n_{\mathrm{cr}}
(\mu_u^{\mathrm{cr}}-\mu_u^{\mathrm{in+cr}})^2.
\]
Thus,
\[
N(\sigma_u^{\mathrm{in+cr}})^2
\geq
\sum_{x\in R_u^{\mathrm{cr}}}
(x-\mu_u^{\mathrm{cr}})^2
=
n_{\mathrm{cr}}
(\sigma_u^{\mathrm{cr}})^2.
\]
Dividing both sides by $N$ yields
\[
(\sigma_u^{\mathrm{in+cr}})^2
\geq
\frac{n_{\mathrm{cr}}}{N}
(\sigma_u^{\mathrm{cr}})^2
=
\alpha
(\sigma_u^{\mathrm{cr}})^2.
\]
\hfill$\square$

\subsection{Proof of Theorem~\ref{thm:stability_main}}
\label{app:proof_stability}

We show that coupling attenuates the \emph{mean-shift-induced} perturbation in the cross-domain policy update.

\paragraph{Step 1: Isolate the mean-shift component.}
Define the mean-shift terms of the uncoupled and coupled cases as
\[
b^{\mathrm{unc}}_{u}
:=
\mu_{u}^{\mathrm{cr}}-(\mu_{u}^{\mathrm{cr}})^\star,
\qquad
b^{\mathrm{cpl}}_{u}
:=
\mu_{u}^{\mathrm{in+cr}}-(\mu_{u}^{\mathrm{in+cr}})^\star.
\]
Consider the portion of the cross-domain normalized advantage that arises solely from replacing the oracle mean by the noisy empirical mean.
This contributes the common mean-shift term $b/\sigma$ to all cross-domain samples in the same user group and hence induces the following perturbation in the update:
\[
U(b_u,\sigma_u)
:=
\frac{1}{n_{\mathrm{cr}}}
\sum_{j=1}^{n_{\mathrm{cr}}}
\frac{b_u}{\sigma_u}
\Delta_{u,j}^{\mathrm{cr}}.
\]
Equivalently, defining
\[
\bar{\Delta}_u^{\mathrm{cr}}
:=
\frac{1}{n_{\mathrm{cr}}}
\sum_{j=1}^{n_{\mathrm{cr}}}
\Delta_{u,j}^{\mathrm{cr}},
\]
we can write
\[
U(b_u,\sigma_u)
=
\frac{b_u}{\sigma_u}
\bar{\Delta}_u^{\mathrm{cr}}.
\]
Accordingly, the uncoupled and coupled mean-shift perturbations are
\[
U(b^{\mathrm{unc}}_{u},\sigma_{u}^{\mathrm{cr}})
\qquad\text{and}\qquad
U(b^{\mathrm{cpl}}_{u},\sigma_{u}^{\mathrm{in+cr}}).
\]

\paragraph{Step 2: Compare the perturbations using the mean-shift relation and the pooled standard deviation bound.}
From \eqref{eq:app_b_cpl_alpha_b_unc}, we have
\[
b^{\mathrm{cpl}}_u
=
\alpha b^{\mathrm{unc}}_u,
\qquad
\alpha=\frac{n_{\mathrm{cr}}}{N}.
\]
Therefore,
\[
\left\|
U(b^{\mathrm{cpl}}_u,\sigma_u^{\mathrm{in+cr}})
\right\|_2^2
=
\left\|
\frac{\alpha b^{\mathrm{unc}}_u}
{\sigma_u^{\mathrm{in+cr}}}
\bar{\Delta}_u^{\mathrm{cr}}
\right\|_2^2
=
\frac{\alpha^2 (b^{\mathrm{unc}}_u)^2}
{(\sigma_u^{\mathrm{in+cr}})^2}
\left\|
\bar{\Delta}_u^{\mathrm{cr}}
\right\|_2^2.
\]
By Lemma~\ref{lem:pooled_std_lower_bound},
\[
(\sigma_u^{\mathrm{in+cr}})^2
\geq
\alpha
(\sigma_u^{\mathrm{cr}})^2.
\]
Hence,
\[
\left\|
U(b^{\mathrm{cpl}}_u,\sigma_u^{\mathrm{in+cr}})
\right\|_2^2
\leq
\frac{\alpha^2 (b^{\mathrm{unc}}_u)^2}
{\alpha(\sigma_u^{\mathrm{cr}})^2}
\left\|
\bar{\Delta}_u^{\mathrm{cr}}
\right\|_2^2
=
\alpha
\frac{(b^{\mathrm{unc}}_u)^2}
{(\sigma_u^{\mathrm{cr}})^2}
\left\|
\bar{\Delta}_u^{\mathrm{cr}}
\right\|_2^2.
\]
The right-hand side is exactly
\[
\alpha
\left\|
U(b^{\mathrm{unc}}_u,\sigma_u^{\mathrm{cr}})
\right\|_2^2.
\]
Therefore,
\begin{equation}
\left\|
U(b^{\mathrm{cpl}}_u,\sigma_u^{\mathrm{in+cr}})
\right\|_2^2
\leq
\alpha
\left\|
U(b^{\mathrm{unc}}_u,\sigma_u^{\mathrm{cr}})
\right\|_2^2.
\label{eq:app_pointwise_update_perturbation}
\end{equation}

\paragraph{Step 3: Take expectations.}
Since $0<\alpha\leq 1$, taking expectations on both sides of \eqref{eq:app_pointwise_update_perturbation} gives
\[
\mathbb{E}\!\left[
\left\|
U(b^{\mathrm{cpl}}_u,\sigma_u^{\mathrm{in+cr}})
\right\|_2^2
\right]
\leq
\alpha
\mathbb{E}\!\left[
\left\|
U(b^{\mathrm{unc}}_u,\sigma_u^{\mathrm{cr}})
\right\|_2^2
\right]
\leq
\mathbb{E}\!\left[
\left\|
U(b^{\mathrm{unc}}_u,\sigma_u^{\mathrm{cr}})
\right\|_2^2
\right].
\]
This proves the claimed attenuation of the mean-shift-induced update perturbation under coupled normalization.
\hfill$\square$

\section*{Limitations}
ASP relies on LLM-generated pseudo supervision, which may introduce noise, although our validation results, ablation studies, and reward calibration show that it provides useful and robust training signals. 
Another limitation is that ASP incurs a non-trivial one-time generation cost; however, this cost is incurred offline and can be amortized over downstream training and deployment, making it increasingly practical in the current token-economy setting. 
Future work will investigate how such recommendation models can be continually updated using real-world user feedback collected after deployment.

\section*{Societal Impact}
This work can improve recommendation quality in non-overlapping cross-domain settings without requiring explicit user identity matching across platforms. 
By avoiding direct sharing or alignment of user-level information across domains, it may also help reduce privacy risks in cross-platform recommendation scenarios. 
At the same time, as with any recommender system, deployment should consider potential risks related to privacy, fairness, popularity bias, user control, and over-personalization.


\end{document}